\pdfoutput=1
\documentclass[
  10pt,
  twocolumn,
  twoside,
]{article}

\usepackage[numbers,round,comma,sort&compress]{natbib}
\setcitestyle{square}

\usepackage[
  left=0.65in,
  right=0.65in,
  top=0.65in,
  bottom=0.65in,
]{geometry}

\usepackage{titlesec}
\titleformat{\section}{\raggedright\large\bfseries}{\thesection}{1em}{}
\titleformat{\subsection}{\raggedright\large}{\thesubsection}{1em}{}
\usepackage{ragged2e}

\usepackage[font=small,labelfont=bf]{caption}

\usepackage{fancyhdr}
\usepackage[realmainfile]{currfile}
\newcommand{\filenamebase}{measuring-walkability}

\input{measuring-walkability.settings.tex}

\newcommand{\walkindex}{\mathrm{NWI}}

\newcommand{\rankintersection}{w}
\newcommand{\ranktransit}{x}
\newcommand{\rankemploymentmix}{y}
\newcommand{\rankemploymenthousehold}{z}

\newcommand{\happiness}{h}

\newcommand{\corr}{\rho}

\newcommand{\numblockgroupstotal}{220{,}730}
\newcommand{\numblockgroupsanalyzed}{209{,}460}
\newcommand{\blockgroupcoverage}{94.9\%}
\newcommand{\numblockgroupslow}{184{,}908}
\newcommand{\numblockgroupshigh}{24{,}552}
\newcommand{\medianblockgrouppopulation}{1{,}246}

\newcommand{\numtweetsapprox}{150 million}
\newcommand{\numtweetsexact}{149.9 million}
\newcommand{\numtweetsdaily}{155.0 million}
\newcommand{\numwords}{1.8 billion}
\newcommand{\studystartdate}{April 28, 2013}
\newcommand{\studyenddate}{April 28, 2015}

\newcommand{\walkthreshold}{15}

\newcommand{\corrall}{0.13}
\newcommand{\corrhigh}{0.28}

\newcommand{\sentimentlow}{5.94}
\newcommand{\sentimenthigh}{5.99}

\setboolean{twocolswitch}{true}

\usepackage{natbib}
\setcitestyle{square}
\raggedright

\usepackage{authblk}

\begin{document}

\title{\protect
Language use on Twitter reveals a threshold in urban walkability above which sentiment rises

}

\renewcommand*{\Authsep}{, }
\renewcommand*{\Authand}{, }
\renewcommand*{\Authands}{, }
\renewcommand*{\Affilfont}{\normalsize\normalfont}
\renewcommand*{\Authfont}{\bfseries}
\setlength{\affilsep}{2em}

\author[1]{Phineas~Wormser}
\author[2]{Mikaela~Irene~Fudolig}
\author[1]{Michael~V.~Arnold}
\author[1,3,4,5]{Peter~Sheridan~Dodds}
\author[1,6*]{Christopher~M.~Danforth}

\affil[1]{
  Computational Story Lab,
  Vermont Complex Systems Institute,
  Vermont Advanced Computing Center,
  MassMutual Center of Excellence for Complex Systems and Data Science,
  University of Vermont,
  Burlington,
  VT 05405,
  US
}

\affil[2]{
School of Computer and Mathematical Sciences,
Adelaide~University,~North~Terrace~Campus,~Adelaide,~SA~5005,~Australia
}

\affil[3]{
  Department of Computer Science,
  University of Vermont,
  Burlington,
  VT 05405,
  US
}

\affil[4]{
  Santa Fe Institute,
  1399 Hyde Park Rd,
  Santa Fe,
  NM 87501,
  US
}

\affil[5]{
  Complexity Science Hub,
  Metternichgasse 8,
  1030 Vienna,
  Austria
}

\affil[6]{
  Department of Mathematics \& Statistics,
  University of Vermont,
  Burlington,
  VT 05405,
  US
  }

\date{\today}

\maketitle

\mbox{}

\bigskip
\bigskip
\bigskip

\hspace*{50pt}
\begin{minipage}{300pt}

  \begin{tabular}{>{\raggedright\arraybackslash}p{180pt}p{30pt}p{180pt}}

    \parbox{180pt}{    
      \begin{loglinebox}[Logline]
        \raggedright
        \begin{textblock}
\item
  Across \numblockgroupsanalyzed{} US census block groups,
\item
  the sentiment of geolocated tweets stays flat until a neighborhood passes a walkability threshold of \walkthreshold{},
\item
  after which it rises steadily
\item
  and talk shifts from home and family to parks, restaurants, and buses.
\end{textblock}
 
        \smallskip
      \end{loglinebox}
    }

    &
    
    &
    
    \parbox{180pt}{    
      \includegraphics[width=180pt,valign=m,frame]{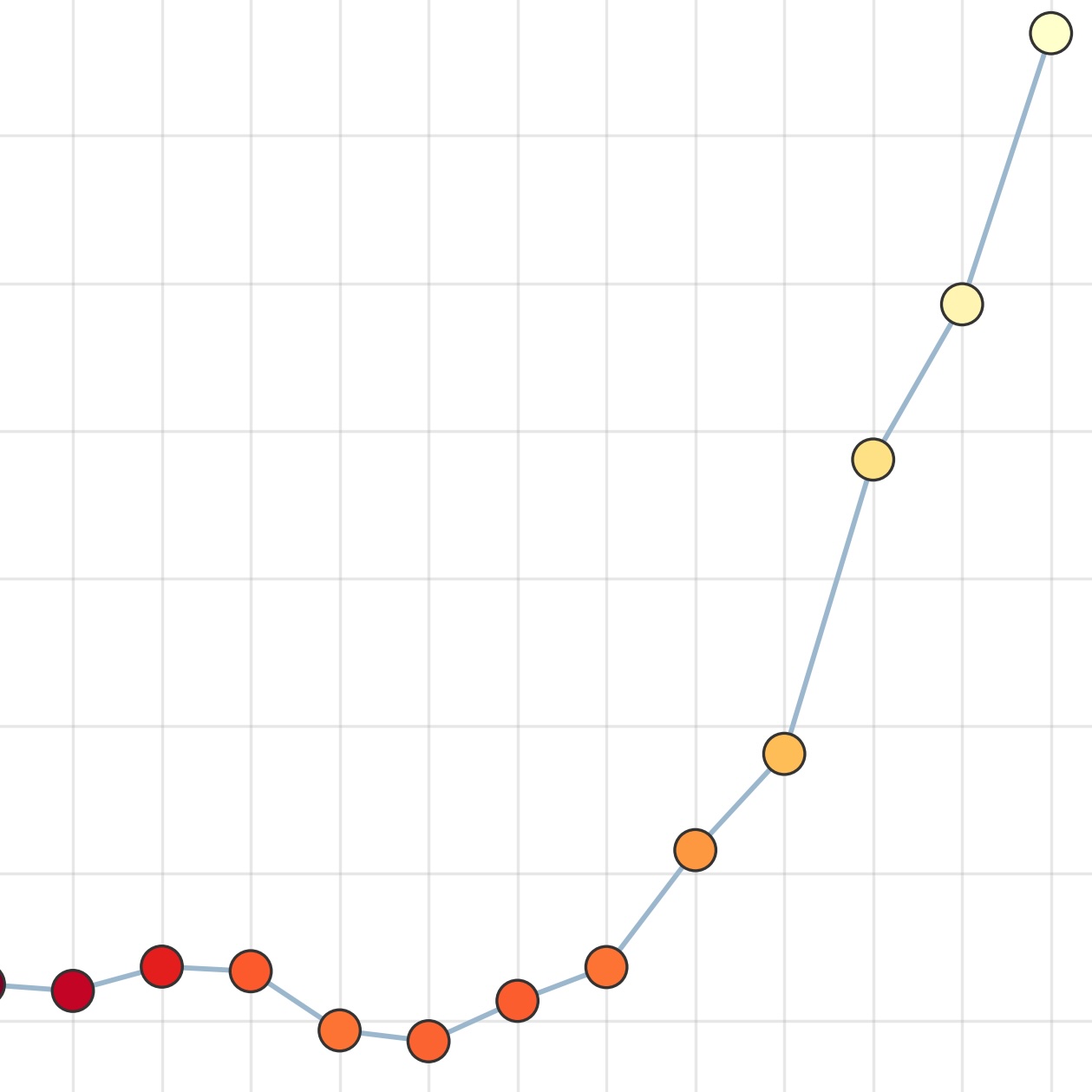}
    }
    
  \end{tabular}
  
\end{minipage}

\clearpage

\newgeometry{
  left=2in,
  right=2in,
  top=1in,
  bottom=1in,
  }

\onecolumn

\renewcommand{\baselinestretch}{1.25}
\selectfont

\begin{abstractbox}[Abstract]
  \raggedright
  
\begin{textblock}
\item
Walkability,
\item
defined as the extent to which urban form supports walking as the primary method of transportation,
\item
has been widely theorized to enhance social capital.
\item
Existing empirical research has predominantly relied on survey data or aggregate statistics,
\item
with limited attention to individual daily patterns of life.
\item
In the present study,
\item
using two years of geolocated tweets from the United States,
\item
we connect 1.8 billion words to the US Environmental Protection Agency's National Walkability Index at the census block group level
\item
to explore the relationship between walkability and language use.
\item
Across 209,460 block groups,
\item
average sentiment is essentially flat from walkability index 1 (low) through 15 (moderately high)
\item
and rises steadily thereafter.
\item
Among block groups with moderately high to high walkability (index \walkthreshold{} and above),
\item
the walkability index is positively associated with sentiment even when controlling for activity density (jobs and housing units per acre)
\item
and the share of low-wage workers, a proxy for local income
\item
(standardized coefficient 0.14 to 0.23, compared with $-0.03$ below index \walkthreshold{}).
\item
Tweets from more walkable areas 
contain relatively more words relating to
\item
community,
\item
cultural activities,
\item
destinations,
\item
food,
\item
public transportation,
\item
and positivity.
\item
Less walkable areas show more
\item
home- and family-related terms,
\item
more conversational language,
\item
and greater use of personal pronouns.
\item
Additionally,
\item
negative adjectives,
\item
words for negative emotions,
\item
expletives,
\item
and profanities
\item
are negatively associated with walkability.
\item
Our findings suggest urban form is related to not only aggregate sentiment
\item
but also everyday linguistic expression
\item
and,
\item
by extension,
\item
the daily experiences of individuals.
\end{textblock}

  \smallskip
\end{abstractbox}

\begin{infobox}[Keywords]
  \centering
  walkability;
built~environment;
urban~design;
National~Walkability~Index;
sentiment~analysis;
hedonometrics;
word~shift~graphs;
language~use;
Twitter;
computational~social~science.

 \smallskip
\end{infobox}

\renewcommand{\baselinestretch}{1}
\selectfont

\twocolumn

\restoregeometry

\clearpage

\section{Background}
\label{sec:walkability.background}

\begin{textblock}
\item
  Walkability refers broadly to whether the urban form and infrastructure of a neighborhood make it navigable and pleasant on foot.
\item
  Theories in urban design have long linked walkability to community health.
\item
  Jane Jacobs~\cite{jacobs1961a} and Robert Putnam~\cite{putnam2000a}
\item
  have argued that the physical layout of urban neighborhoods profoundly affects the social lives of their inhabitants~\cite{lund2002a}.
\item
  Jacobs emphasized the role of
\item
  street-level interactions,
\item
  diversity of land use,
\item
  and pedestrian-oriented spaces
\item
  in creating connected communities.
\item
  Putnam's work on the decline in social capital in the United States (US) suggested that neighborhood design can either promote or hinder civic participation and social connectedness,
\item
  with sprawling suburban environments associated with declines in social capital.
\end{textblock}

\begin{textblock}
\item
  Such theoretical frameworks suggest that walkability can foster more frequent and meaningful social interactions.
\item
  This contrasts with low-density,
\item
  car-dependent neighborhoods,
\item
  particularly common in the US,
\item
  which critics argue~\cite{kim2004a,shoup2005a,speck2013a} encourage isolation,
\item
  reducing spontaneous encounters
\item
  and limiting opportunities for social engagement.
\item
  Despite broad acceptance of these theories in urban planning circles,
\item
  empirical validation at large scales has only begun relatively recently
\item
  and remains surprisingly limited.
\end{textblock}

\begin{textblock}
\item
  With the release of datasets that quantify walkability~\cite{walkscore-methodology} in the past 10--15 years,
\item
  researchers have empirically verified that walkability positively affects physical health~\cite{wang2023a,vandyck2010a,althoff2025a}
\item
  and economic activity~\cite{pivo2011a}.
\item
  Walkability may also influence, or at least be correlated with, mood and subjective well-being;
\item
  for instance,
\item
  one recent study found that living in a highly walkable neighborhood was directly associated with greater happiness for adults~\cite{leyden2024a}.
\item
  A survey by Leyden~\cite{leyden2003a} in Galway, Ireland found residents of pedestrian-friendly,
\item
  mixed-use neighborhoods knew their neighbors better
\item
  and were more socially engaged than those in car-centric suburbs.
\item
  Rogers \etal~\cite{rogers2011a} and others have reported similar results in larger samples,
\item
  further supporting the relationship between walkable neighborhoods and social capital~\cite{wood2010a}.
\item
  Both Kent \etal~\cite{kent2017a} and Pfeiffer \etal~\cite{pfeiffer2020a} found neighborhood walkability to be positively associated with respondents' self-reported measures of life satisfaction.
\item
  Insufficient social connection can have the same impact on premature death as smoking 15 cigarettes a day~\cite{holt-lunstad2017a}.
\item
  Specifically,
\item
  social isolation and loneliness increase the risk of premature death by 29\% and 26\%,
\item
  respectively~\cite{holt-lunstad2015a}.
\item
  With increasing evidence of a rise in mental health issues~\cite{twenge2019a} due to isolation and loneliness~\cite{us-surgeon-general2023a},
\item
  understanding the relationship between urban design and social and community health is vital in improving public health outcomes.
\end{textblock}

\begin{textblock}
\item
  Surveys are the core methodology used in urban design research.
\item
  In general, surveys are and will remain fundamental to the measurement of human experience.
\item 
  However, surveys naturally have limitations,
\item 
  and can be complemented and augmented with 
  computational approaches.
\item
  Surveys are often limited in geographical scope to a single city.
\item
  Other concerns include potential self-report biases
\item
  and the significant time or cost of conducting large surveys.
\item
  For example,
\item
  many influential studies of walkability and social life
\item
  (Jacobs' observations in mid-century New York,
\item
  Leyden's 2003 Galway survey,
\item
  etc.)
\item
  were essentially case studies of specific locales.
\item
  While rich in detail,
\item
  such studies may not reflect broader patterns across diverse cities or populations.
\item
  Large-scale datasets and computational methods offset these concerns by covering much bigger samples across many locations,
\item
  and by measuring behavior directly.
\end{textblock}

\begin{textblock}
\item
  The explosion in availability of social media data over the last 20 years has led to a broad expansion of the usage of computational methods to examine populations at large scales~\cite{mitchell2013a,ghosh2013a,chen2014a,garcia-palomares2018a,dodds2011e,alshaabi2021c},
\item
  including with respect to urban form~\cite{djokic2025a}.
\item
  The social media platform Twitter (now X) provides a uniquely rich textual database for computational social science research.
\item
  Approximately 500 million tweets were sent per day during our study period~\cite{krikorian2013a},
\item
  with previous studies~\cite{burton2012a} finding approximately 2\% of these to be geotagged.
\end{textblock}

\begin{textblock}
\item
  Scholars have used Twitter data to study diverse social phenomena.
\item
  Natural language processing methods can quantify the sentiment of a text,
\item
  which can then be related to other information~\cite{alajajian2017a}.
\item
  Nguyen \etal\ analyzed geotagged tweets to create neighborhood indicators for happiness, food, and physical activity~\cite{nguyen2016a}.
\item
  While results have been mixed,
\item
  measuring social media has also shown promise for successfully predicting public opinion~\cite{oconnor2010a},
\item
  including election outcomes~\cite{tumasjan2010a,ceron2014a}.
\item
  Twitter has also been used to measure collective emotional responses during crises and natural disasters,
\item
  providing timely insights into public reactions~\cite{wu2023a},
\item
  information dissemination~\cite{emery2021a},
\item
  and recovery dynamics following events such as earthquakes and hurricanes~\cite{crooks2013a,arnold2021hurricanes}.
\end{textblock}

\begin{textblock}
\item
  Moreover,
\item
  Twitter has been employed extensively to understand emotional patterns across populations~\cite{dodds2011e}.
\item
  By assigning sentiment values to individual words
\item
  and aggregating scores across geographic and temporal dimensions,
\item
  such studies demonstrated the potential of Twitter to systematically capture real-time variations in public mood,
\item
  happiness,
\item
  and subjective well-being.
\end{textblock}

\begin{textblock}
\item
  Urban researchers have increasingly used Twitter data to investigate relationships between place and expressed sentiment.
\item
  Twitter is well suited to this question:
\item
  Its geotagged posts resolve to fine spatial units,
\item
  accumulate continuously rather than at a single survey moment,
\item
  and capture unprompted,
\item
  everyday language across a far larger and more geographically diverse population than any single-city study could reach.
\item
  Mitchell \etal~\cite{mitchell2013a} demonstrated the potential of this approach at a national scale,
\item
  linking Twitter sentiment to demographic and objective characteristics of place across US states and cities
\item
  and finding that word-level expression tracks meaningfully with a location's socioeconomic and health profile.
\item
  Most closely related to the present study,
\item
  Lee examined geolocated tweets across Los Angeles city blocks
\item
  and found that positive sentiment was associated with both walkability and the presence of third places~\cite{lee2024a}.
\item
  Such research has provided preliminary evidence suggesting that urban design features can influence emotional expression and community sentiment as reflected in digital communication.
\item
  With evidence of an association within a single city,
\item
  it remains an open question how walkability relates to language use across the full national range of urban form.
\item
  Existing studies have largely been confined to individual cities or metropolitan areas~\cite{kim2004a,leyden2024a,leyden2003a,lee2024a},
\item
  leaving a need for research spanning a wider geographic range---including the suburban and rural areas where a substantial majority of Americans live~\cite{parker2018a}.
\end{textblock}

\begin{textblock}
\item
  In other related work,
\item
  Alajajian \etal\ developed the ``Lexicocalorimeter,''
\item
  a language-analysis tool that quantifies the caloric balance of foods and activities mentioned in millions of geotagged tweets.
\item
  Using it,
\item
  they found that US states with more walkable,
\item
  active lifestyles---those tweeting more about walking and exercise relative to calorie-dense foods---also tended to have better health and well-being outcomes~\cite{alajajian2017a}.
\end{textblock}

\begin{textblock}
\item
  Yet the few studies connecting walkability to Twitter sentiment have focused on establishing that a relationship exists,
\item
  rather than the language that produces it.
\item
  The specific linguistic content that distinguishes how people write in more- versus less-walkable neighborhoods---the words,
\item
  topics,
\item
  and everyday concerns that shift as walkability changes---has received little attention,
\item
  despite being precisely what would connect aggregate sentiment back to lived daily experience.
\item
  Characterizing this linguistic signature,
\item
  and doing so across the full urban-to-rural gradient rather than within a single city,
\item
  is the gap the present study aims to address.
\end{textblock}

\begin{textblock}
\item
  In this work,
\item
  we use the hedonometer,
\item
  a validated word-level sentiment analysis method,
\item
  to explore how neighborhood walkability relates to sentiment expression and word usage on Twitter at a national scale.
\item
  We use geolocated tweets collected from across the US together with the US Environmental Protection Agency's (EPA) Smart Location Database (SLD),
\item
  which provides measurements of walkability based on
\item
  intersection density,
\item
  transit access,
\item
  employment mix,
\item
  and residential-commercial diversity
\item
  at the census block group level.
\item
  By aggregating tweets into groups defined by their walkability indices
\item
  and applying sentiment analysis,
\item
  we quantify differences in sentiment
\item
  and uncover linguistic patterns associated with varying levels of walkability.
\item
  This approach not only allows us to test theoretical predictions about urban form and community well-being,
\item
  but also offers novel insights into the everyday language and lived experiences that characterize neighborhoods of differing design.
\end{textblock}

\section{Methods}
\label{sec:walkability.methods}

\begin{textblock}
\item
  To investigate the relationship between neighborhood walkability and patterns of word expression on social media,
\item
  we combined data from two sources:
\item
  The EPA's Smart Location Database~\cite{epa2021a},
\item
  from which a Walkability Index~\cite{epa2021b} for every census block group in the US can be computed,
\item
  and geolocated tweets obtained from Twitter.
\item
  This allowed us to integrate fine-grained geographic and linguistic information at a national scale.
\item
  Below,
\item
  we first describe each dataset
\item
  and then detail our analytical approach,
\item
  including how we measured sentiment
\item
  and identified key word-level patterns associated with differences in neighborhood walkability.
\end{textblock}

\subsection{Datasets}
\label{sec:walkability.datasets}

\subsubsection{National Walkability Index}
\label{sec:walkability.datasets-walkability-index}

\begin{textblock}
\item
  The EPA's Smart Location Database~\cite{epa2021a} provides comprehensive data on neighborhood characteristics across the US,
\item
  including metrics that quantify walkability at the census block group (CBG) level.
\item
  A CBG is a statistical subdivision of a census tract that typically contains 600--3,000 people~\cite{us-census-bureau-garm}.
\item
  For this study,
\item
  we used the dataset contemporaneous to our study window,
\item
  collected and published in 2014~\cite{epa2014a}.
\item
  The EPA dataset provides complete national coverage for all census block groups within the US,
\item
  totaling \numblockgroupstotal{} CBGs.
\item
  For regional comparisons,
\item
  block groups were classified by gross activity density (jobs and housing units per acre of land not protected from development; variable D1D in the Smart Location Database) as
\item
  rural (below 0.5),
\item
  suburban (0.5 to 6),
\item
  or urban (6 or above).
\end{textblock}

\begin{textblock}
\item
  The EPA's National Walkability Index assigns each CBG a score from 1 (lowest relative support for walking) to 20 (highest)
\item
  using four inputs drawn from the SLD:
\item
  intersection density,
\item
  proximity to transit,
\item
  employment mix (diversity),
\item
  and employment--household mix.
\item
  Each input is first ranked nationally,
\item
  and the final index is a weighted average of these ranked inputs.
\item
  Specifically,
\item
  if we denote the ranked input scores for a block group as
\item
  $\rankintersection$ (intersection density),
\item
  $\ranktransit$ (proximity to transit),
\item
  $\rankemploymentmix$ (employment mix),
\item
  and $\rankemploymenthousehold$ (employment--household mix),
\item
  the EPA's formula is:
  \begin{equation}
    \textnormal{National Walkability Index}
    =
    \frac{
      \rankintersection
    }{
      3
    }
    +
    \frac{
      \ranktransit
    }{
      3
    }
    +
    \frac{
      \rankemploymentmix
    }{
      6
    }
    +
    \frac{
      \rankemploymenthousehold
    }{
      6
    }
    .
    \label{eq:walkability.national-walkability-index}
  \end{equation}
\end{textblock}

\begin{textblock}
\item
  The National Walkability Index that the EPA currently distributes is computed from the 2021 Smart Location Database.
\item
  To obtain a measure contemporaneous with our 2013--2015 tweet corpus,
\item
  we computed the index ourselves from the 2014 Smart Location Database (version 2) using the same four inputs~\cite{epa2021b,epa2021a}.
\item
  Each input was ranked nationally across all block groups
\item
  and assigned to one of 20 quantiles at five-percentile intervals.
\item
  Proximity to transit required additional handling:
\item
  Distances were inverted so that shorter distances received higher ranks,
\item
  and block groups with no transit stop within the search radius,
\item
  coded as $-99999$ in the database,
\item
  were assigned the lowest rank,
\item
  with the remaining block groups distributed across the quantiles above that floor.
\item
  We validated the procedure by applying it to the 2021 raw inputs
\item
  and confirming that it reproduces the published 2021 index values exactly;
\item
  the identical code was then applied to the 2014 inputs.
\item
  Because ranks are computed separately within each version of the database,
\item
  a 2014 index value expresses a block group's walkability relative to other block groups in 2014.
\item
  We refer to these computed 2014 values as the walkability index throughout.
\end{textblock}

\subsubsection{Geolocated tweets}
\label{sec:walkability.datasets-geolocated-tweets}

\begin{textblock}
\item
  Twitter data was drawn from a collection of geolocated tweets maintained by the Computational Story Lab,
\item
  which contains all tweets carrying exact latitude and longitude coordinates~\cite{compstorylab2023a}.
\item
  Such tweets represent a small fraction of Twitter traffic:
\item
  Burton \etal\ report that approximately 2\% of tweets originating in US time zones carried exact GPS coordinates in 2011~\cite{burton2012a}.
\item
  We considered tweets in the two-year period between \studystartdate{} and \studyenddate{},
\item
  as these years represent the peak volume of geolocated tweets available:
\item
  Geolocated tweets became abundant nationally in 2012
\item
  and declined sharply in April 2015,
\item
  when Twitter made precise location sharing an opt-in feature~\cite{schwartz2022a}
\item
  (Fig.~\ref{fig:walkability.si-tweet-volume} in the Appendix illustrates the volume of geolocated tweets over time).
\item
  Retweets were retained in our analysis,
\item
  as we consider them a valid form of sentiment expression,
\item
  but they are uncommon in this corpus.
\item
  Because Twitter does not attach location data to native retweets~\cite{twitter-geo-docs},
\item
  the retweets that do appear account for fewer than 1\% of the tweets analyzed,
\item
  and consist largely of reposts typed manually by the user.
\item
  The quote retweet feature was introduced by Twitter in April 2015,
\item
  within the final weeks of our study window,
\item
  and so contributes negligibly.
\item
  Collectively,
\item
  our dataset consists of approximately \numtweetsapprox{} tweets and \numwords{} words.
\item
  Each tweet was spatially matched to a specific census block group
\item
  using census-provided shapefiles containing geographic boundaries for all CBGs.
\item
  Geolocated tweets were observed in \numblockgroupsanalyzed{} of the \numblockgroupstotal{} block groups in the Smart Location Database,
\item
  giving \blockgroupcoverage{} national coverage at the block-group level.
\end{textblock}

\begin{textblock}
\item
  To quantify sentiment expressed through language in geolocated tweets,
\item
  we used the hedonometric method developed by Dodds \etal~\cite{dodds2011e}.
\item
  Specifically,
\item
  we employed the Language Assessment by Mechanical Turk (labMT) word list~\cite{dodds2015a},
\item
  a widely used sentiment lexicon comprising approximately 10,000 of the most frequently occurring words aggregated from
\item
  Google Books (English),
\item
  music lyrics,
\item
  the New York Times,
\item
  and Twitter.
\item
  Each word in this lexicon was previously rated by human annotators via Amazon's Mechanical Turk on a scale from 1 (negative) to 9 (positive).
\item
  For example,
\item
  positive words such as ``laughter'' have high scores,
\item
  while negative words such as ``war'' have low scores;
\item
  neutral words,
\item
  like ``to'' or ``also,''
\item
  fall approximately at the midpoint of this sentiment scale.
\end{textblock}

\begin{figure*}[t!]
  \centerfloat
  \includegraphics[width=\textwidth]{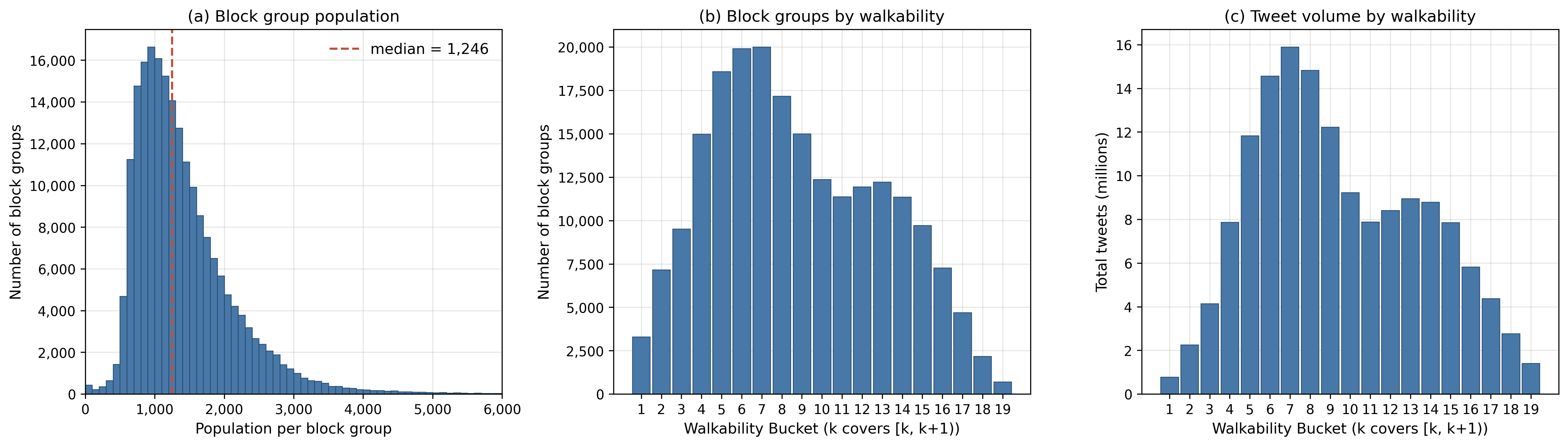}
  \caption[.]{
    \begin{textblock}
    \item
      Distribution of block groups and tweet volume across the study sample
    \item
      ($n = \numblockgroupsanalyzed{}$ census block groups with at least one geolocated tweet,
    \item
      \blockgroupcoverage{} of block groups in the Smart Location Database).
    \item
      \textbf{A}:
    \item
      Block group population from the 2010 Census;
    \item
      the distribution is right-skewed with a median of \medianblockgrouppopulation{} residents (dashed line),
    \item
      and 98.9\% of block groups have fewer than 4,000 residents.
    \item
      The horizontal axis is truncated at 6,000,
    \item
      excluding 571 block groups (0.27\%);
    \item
      a logarithmic axis was also examined
    \item
      but obscured the skew this panel is intended to show.
    \item
      \textbf{B}:
    \item
      Number of block groups in each walkability bin.
    \item
      \textbf{C}:
    \item
      Total tweet volume in each walkability bin (\numtweetsexact{} tweets).
    \item
      Walkability is the reconstructed 2014 National Walkability Index,
    \item
      binned as $[k, k+1)$ with the final bin closed at $[19, 20]$.
    \end{textblock}
      }
      \label{fig:walkability.distributions}
\end{figure*}

\begin{textblock}
\item
  To examine the relationship between walkability and Twitter sentiment,
\item
  we first aggregated tweets into 19 uniform bins based on their census block group's walkability index,
\item
  ranging from the least walkable ($1 \le \walkindex < 2$) to the most walkable ($19 \le \walkindex \le 20$).
\item
  Because these bins were based on fixed walkability intervals,
\item
  the number of census block groups in each bin varied according to the nationwide distribution of walkability indices (Fig.~\ref{fig:walkability.distributions}B).
\item
  For each bin,
\item
  we calculated the average sentiment using the aggregated word-level scores described above
\item
  and analyzed how sentiment varies with walkability.
\item
    We then computed sentiment for each
    block group's corpus,
\item
  including words from retweeted text.
\item
  Following the approach of Dodds \etal,
\item
  we removed words whose happiness scores are in the range $4 \le \happiness \le 6$
  (these are words with near-neutral average ratings, such as ``the'').
\item
  Excluding such terms has been demonstrated to optimize the method's sensitivity to meaningful emotional variation
\item
  while maintaining robustness against noise~\cite{reagan2017a}.
\item
  We note that this approach does not consider the context or semantic meaning of words within individual tweets;
\item
  rather,
\item
  it estimates sentiment purely from the weighted aggregation of individual word frequencies.
\item
  Although context-free methods can sometimes misrepresent small texts,
\item
  previous research indicates that the aggregation of large quantities of text provides robust and reliable sentiment measures~\cite{reagan2017a}.
\item
  Thus,
\item
  this method's strength lies in its ability to reveal stable,
\item
  population-scale emotional signals
\item
  with minimal computational complexity and reduced analytical bias.
\end{textblock}

\begin{textblock}
\item
  While this initial analysis identified variations in sentiment associated with neighborhood walkability,
\item
  it did not explain the underlying linguistic reasons for these differences.
\item
  To uncover the words driving shifts in sentiment,
\item
  we used the Shifterator,
\item
  an established method for visualizing and explaining pairwise differences in textual sentiment through word frequency contributions~\cite{gallagher2021a}.
\item
  The Shifterator constructs ``word-shift graphs'' that rank words by their absolute contribution to the difference in sentiment between two groups of texts.
\item
  Specifically,
\item
  each word's contribution is calculated based on changes in its frequency between two text corpora
\item
  and its sentiment score.
\end{textblock}

\begin{textblock}
\item
  In our analysis,
\item
  we applied the basic word-shift method in the Shifterator using labMT sentiment scores.
\item
  To capture clear linguistic contrasts associated with extreme differences in walkability,
\item
  we compared two aggregated corpora:
\item
  One combining tweets from lower-walkability block groups (scores from 1--\walkthreshold{})
\item
  and another from higher-walkability block groups (scores from \walkthreshold{} to 20).
\item
  We chose the cutoff of \walkthreshold{} from the results in Sec.~\ref{sec:walkability.sentiment-vs-walkability}:
\item
  it is where sentiment begins to rise with walkability (Fig.~\ref{fig:walkability.sentiment-vs-walkability}).
\item
  Words identified by the Shifterator as having large sentiment contributions---along with several additional words that were considered especially relevant to urban theory or social interaction---were selected for further detailed examination.
\end{textblock}

\begin{textblock}
\item
  We then analyzed these individual words by plotting their frequency across all 19 walkability bins,
\item
  creating plots of word usage versus walkability index.
\item
  These frequency plots allowed us to visualize how the prevalence of specific words changed incrementally across neighborhoods of varying pedestrian friendliness,
\item
  providing deeper insight into the linguistic shifts underlying the observed differences in overall sentiment.
\end{textblock}

\section{Results}
\label{sec:walkability.results}

\begin{textblock}
\item
  We now present an analysis of sentiment and word usage across varying levels of neighborhood walkability.
\item
  We first provide a detailed exploratory overview of the data,
\item
  demonstrating that the distribution and patterns in our large-scale Twitter dataset align with established expectations
\item
  and validate the robustness of our analytical framework.
\item
  We begin with the CBG frame used in our analysis:
\item
  The Smart Location Database covers \numblockgroupstotal{} CBGs nationally,
\item
  of which \numblockgroupsanalyzed{} contain at least one geolocated tweet
\item
  and enter our analysis.
\item
  Fig.~\ref{fig:walkability.distributions}A shows the distribution of CBG population sizes,
\item
  which is right-skewed with a median of \medianblockgrouppopulation{} residents;
\item
  98.9\% of CBGs have fewer than 4,000 residents,
\item
  and fewer than 1\% exceed 6,000.
\item
  We then summarize the geography of walkability at the same spatial resolution.
\item
  Fig.~\ref{fig:walkability.distributions}B plots the number of CBGs in each walkability bin ($1 \le \walkindex < 2$ through $19 \le \walkindex \le 20$);
\item
  this histogram is bimodal,
\item
  with a larger peak around walkability 6--7
\item
  and a secondary peak near 13--14,
\item
  separated by a local minimum around 10--11,
\item
  and relatively few CBGs at the extremes (1--2 and 19--20).
\item
  After establishing the population and walkability distributions,
\item
  we introduce the Twitter corpus.
\item
  Fig.~\ref{fig:walkability.distributions}C shows tweet counts per walkability bin;
\item
  this distribution is also bimodal,
\item
  mirroring the CBG histogram,
\item
  because total tweet volume aggregates over the number of CBGs in each bin.
\item
  Although higher-walkability CBGs generally yield more tweets per block group,
\item
  the relatively small number of these high-walkability CBGs means that the majority of tweets in the dataset originate from moderately walkable neighborhoods.
\end{textblock}

\begin{textblock}
\item
  To further validate our dataset,
\item
  we performed a preliminary check of ``ground truth'' or baseline words whose frequency patterns across the walkability spectrum are well-understood.
\item
  Words associated with automobile dependence,
\item
  such as ``car,''
\item
  peak in moderately walkable neighborhoods
\item
  and fall off sharply in the most walkable.
\item
  Conversely,
\item
  words indicative of public and pedestrian-oriented transportation---such as ``bus''---are roughly flat across most of the walkability range
\item
  and rise steeply in the most walkable neighborhoods.
\item
  These observed patterns provide an intuitive baseline,
\item
  indicating that our Twitter-based measure reflects meaningful differences in the discussions of lifestyle and behavior associated with urban form.
\item
  Detailed visualizations of these baseline word frequency trends across walkability bins are provided in the Appendix (Fig.~\ref{fig:walkability.si-car-bus}).
\end{textblock}

\subsection{Sentiment vs.\ walkability}
\label{sec:walkability.sentiment-vs-walkability}

\begin{textblock}
\item
  We next examined how the overall sentiment of tweets varied across the range of walkability indices.
\item
  Tweets were aggregated into 19 non-overlapping bins based on the walkability index of their census block group ($1 \le \walkindex < 2$ through $19 \le \walkindex \le 20$).
\item
  Sentiment remained relatively stable from walkability indices 1 through \walkthreshold{},
\item
  consistently near 5.92.
\item
  However,
\item
  starting at walkability indices around \walkthreshold{},
\item
  sentiment rose steadily with increasing walkability,
\item
  reaching 6.09 in the highest walkability bin (19--20).
\item
  While individual word scores run from 1 to 9,
  Hedonometer's average scores for texts typically fall between 5 and 7 (an imprint of the positivity bias in language~\cite{dodds2015a}, which is itself a projection of a deeper bias towards safe, low-danger words~\cite{dodds2026b}).
\item
  From the flat lower range to the most walkable bin, sentiment rises by about 0.17 units---a rise of this magnitude on Twitter is comparable to the difference between a natural disaster and a US holiday
\item
  (see \externallink{https://hedonometer.org}{hedonometer.org}).
\end{textblock}

\begin{textblock}
\item
  We computed Pearson correlations between sentiment and walkability across census block groups,
\item
  weighting each block group by its number of tweets,
\item
  since sentiment estimated from only a few tweets is noisy.
\item
  The overall correlation was low
\item
  ($\corr = \corrall{}$, 95\% CI $[0.12, 0.14]$).
\item
  Among block groups with walkability below \walkthreshold{} the correlation was indistinguishable from zero
\item
  ($\corr = -0.01$, 95\% CI $[-0.02, 0.01]$),
\item
  but it rose to $\corr = \corrhigh{}$ (95\% CI $[0.26, 0.31]$) among block groups with walkability above \walkthreshold{}.
\item
  Correlations under alternative weightings appear in Table~\ref{tab:walkability.si-correlations}:
\item
  the association above \walkthreshold{} holds in every version,
\item
  while the overall correlation depends on the weighting.
\item
    These associations persist after adjusting for density and income.
\item
  We regressed sentiment on walkability,
\item
  gross activity density (jobs and housing units per acre)
\item
  and the share of low-wage workers,
\item
  weighting block groups by their number of tweets
\item
  and fitting block groups below and at or above \walkthreshold{} separately
\item
  (Table~\ref{tab:walkability.regression}).
\item
  Because density is highly skewed,
\item
  we entered it both untransformed and log-transformed.
\item
  At or above \walkthreshold{},
\item
  walkability's standardized coefficient remains positive and statistically significant at the 0.05 level in both specifications:
\item
  $0.23$ $[0.20, 0.25]$ with untransformed density
\item
  and $0.14$ $[0.11, 0.17]$ with log-transformed density.
\item
  Below \walkthreshold{},
\item
  it is small and slightly negative ($-0.03$ in both).
\item
  Sentiment is lower where the share of low-wage workers is higher,
\item
  but income explains almost none of walkability's association:
\item
  adjusting for the low-wage share alone changes the correlation above \walkthreshold{} (\corrhigh{}) by less than 3\%.
\item
  Most of the reduction comes from activity density:
\item
  controlling for both density and the low-wage share,
\item
  the partial correlation between walkability and sentiment above \walkthreshold{} is 0.24 with untransformed density
\item
  and 0.14 with log-transformed density.
\item
  To confirm robustness,
\item
  we tested this pattern using finer walkability resolutions,
\item
  where the observed sentiment increase remained consistent.
\item
  Detailed plots at these finer resolutions are provided in the Appendix (Fig.~\ref{fig:walkability.si-sentiment-bin-widths}).
\end{textblock}

\begin{table*}[t!]
  \centering
  \renewcommand{\arraystretch}{1.2}
  \setlength{\tabcolsep}{9pt}
  \caption[.]{
    \begin{textblock}
    \item
    Tweet-weighted regressions of sentiment on walkability, gross activity density (jobs and housing units per acre) and the share of low-wage workers,
    \item
    fitted separately for block groups below and at or above walkability \walkthreshold{}.
    \item
    Density enters either untransformed or log-transformed;
    \item
    before log-transforming, the 468 block groups with zero density were assigned half the smallest positive value.
    \item
    Entries are standardized coefficients,
    \item
    in standard deviations of sentiment per standard deviation of each variable,
    \item
    with 95\% bootstrap confidence intervals from 1,000 resamples of block groups in brackets.
    \end{textblock}
  }
  \label{tab:walkability.regression}
  \medskip
  \begin{tabular}{lcccc}
    \hline\noalign{\vskip 3pt}
    & \multicolumn{2}{c}{$\walkindex < \walkthreshold{}$ ($n = \numblockgroupslow{}$)}
    & \multicolumn{2}{c}{$\walkindex \ge \walkthreshold{}$ ($n = \numblockgroupshigh{}$)} \\
    \cline{2-3}\cline{4-5}\noalign{\vskip 3pt}
    & Raw density & Log density & Raw density & Log density \\[3pt]
    \hline\noalign{\vskip 3pt}
    Walkability      & $-0.03$          & $-0.03$          & $0.23$           & $0.14$           \\
                     & $[-0.04, -0.02]$ & $[-0.04, -0.01]$ & $[0.20, 0.25]$   & $[0.11, 0.17]$   \\[3pt]
    Activity density & $0.13$           & $0.03$           & $0.21$           & $0.34$           \\
                     & $[0.11, 0.15]$   & $[0.02, 0.05]$   & $[0.17, 0.26]$   & $[0.28, 0.39]$   \\[3pt]
    Low-wage share   & $-0.14$          & $-0.14$          & $-0.20$          & $-0.17$          \\
                     & $[-0.15, -0.13]$ & $[-0.15, -0.13]$ & $[-0.23, -0.17]$ & $[-0.19, -0.14]$ \\[3pt]
    \hline\noalign{\vskip 3pt}
    $R^2$            & $0.04$           & $0.02$           & $0.18$           & $0.24$           \\[3pt]
    \hline
  \end{tabular}
\end{table*}

\begin{figure}[t!]
  \centerfloat
  \includegraphics[width=\linewidth]{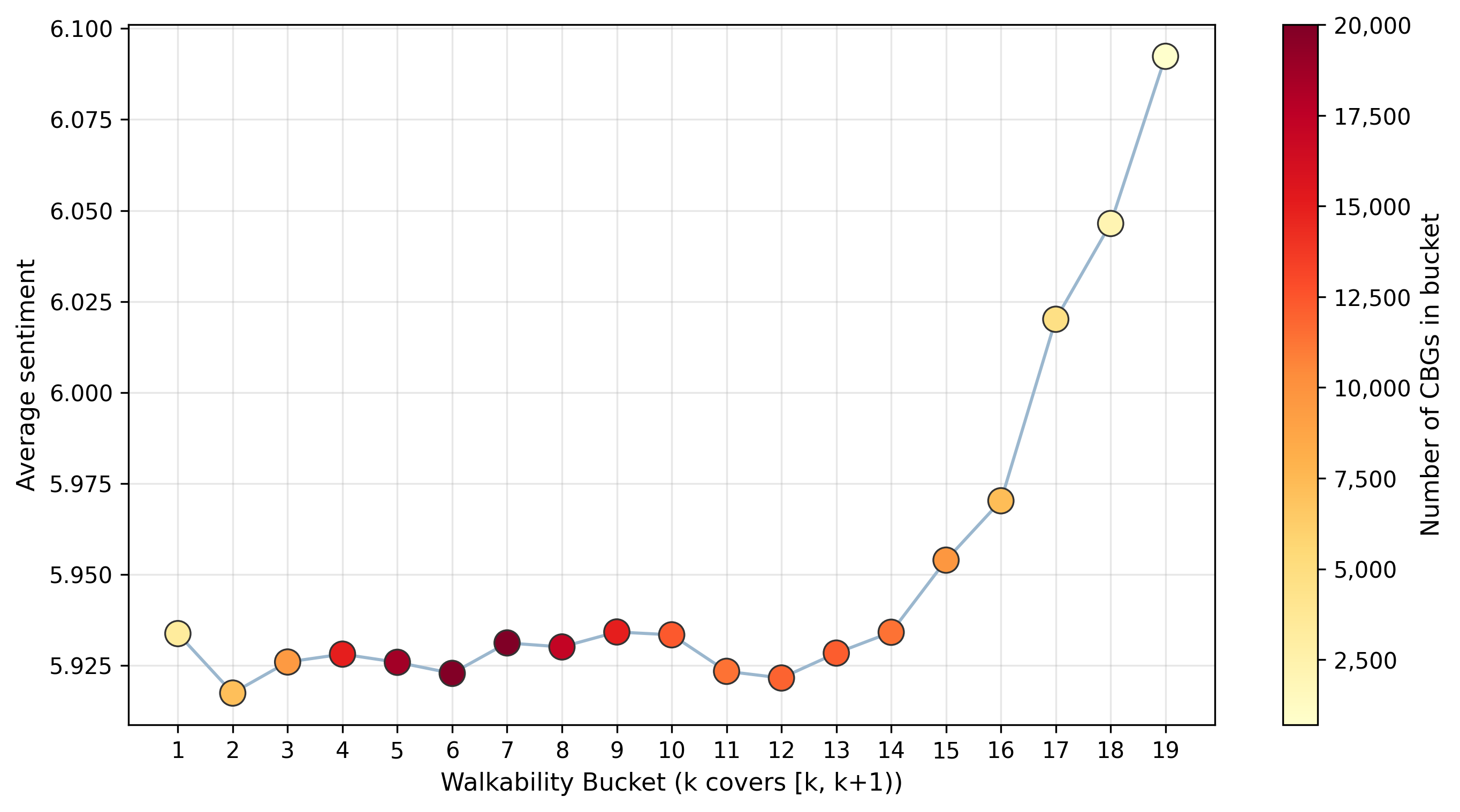}
  \caption[.]{
    \begin{textblock}
    \item
      Average sentiment by walkability bin.
    \item
      Each point is the average sentiment of all words contributed by block groups in that bin,
    \item
      with each block group weighted by the number of words it supplies,
    \item
      computed from labMT scores after removing neutral words ($4 \le \happiness \le 6$).
    \item
      Marker color indicates the number of block groups contributing to each bin.
    \item
      Sentiment is essentially flat across bins 1--14 (range 5.92--5.93)
    \item
      and rises monotonically thereafter,
    \item
      reaching 6.09 in the most walkable bin.
    \end{textblock}
  }
  \label{fig:walkability.sentiment-vs-walkability}
\end{figure}

\subsection{Word-shift graph analysis}
\label{sec:walkability.word-shift-analysis}

\begin{textblock}
\item
  To understand which words specifically drove the observed increase in sentiment at higher walkability indices,
\item
  we employed a pairwise word-shift analysis using the Shifterator~\cite{gallagher2021a}.
\item
  Here,
\item
  we highlight the results of one primary comparison between aggregated tweets from lower-walkability neighborhoods
\item
  ($1 \le \walkindex < \walkthreshold{}$; $n = \numblockgroupslow{}$ block groups)
\item
  and higher-walkability neighborhoods
\item
  ($\walkthreshold{} \le \walkindex \le 20$; $n = \numblockgroupshigh{}$).
\item
  We use $\walkindex = \walkthreshold{}$ as the cutoff because this is where sentiment begins to rise with walkability (Fig.~\ref{fig:walkability.sentiment-vs-walkability});
\item
  it therefore separates the broad,
\item
  sentiment-stable range of neighborhoods (1--\walkthreshold{})
\item
  from the smaller set of highly walkable neighborhoods (\walkthreshold{}--20) over which the increase occurs.
\item
  The two groups are deliberately asymmetric in width:
\item
  The lower range is wide because sentiment is essentially flat throughout it,
\item
  so aggregating across it is appropriate,
\item
  whereas the narrower upper range isolates the region where the relationship of interest emerges.
\end{textblock}

\begin{figure*}[t!]
  \centerfloat
  \begin{minipage}[c]{\columnwidth}
    \centering
    \includegraphics[width=\linewidth]{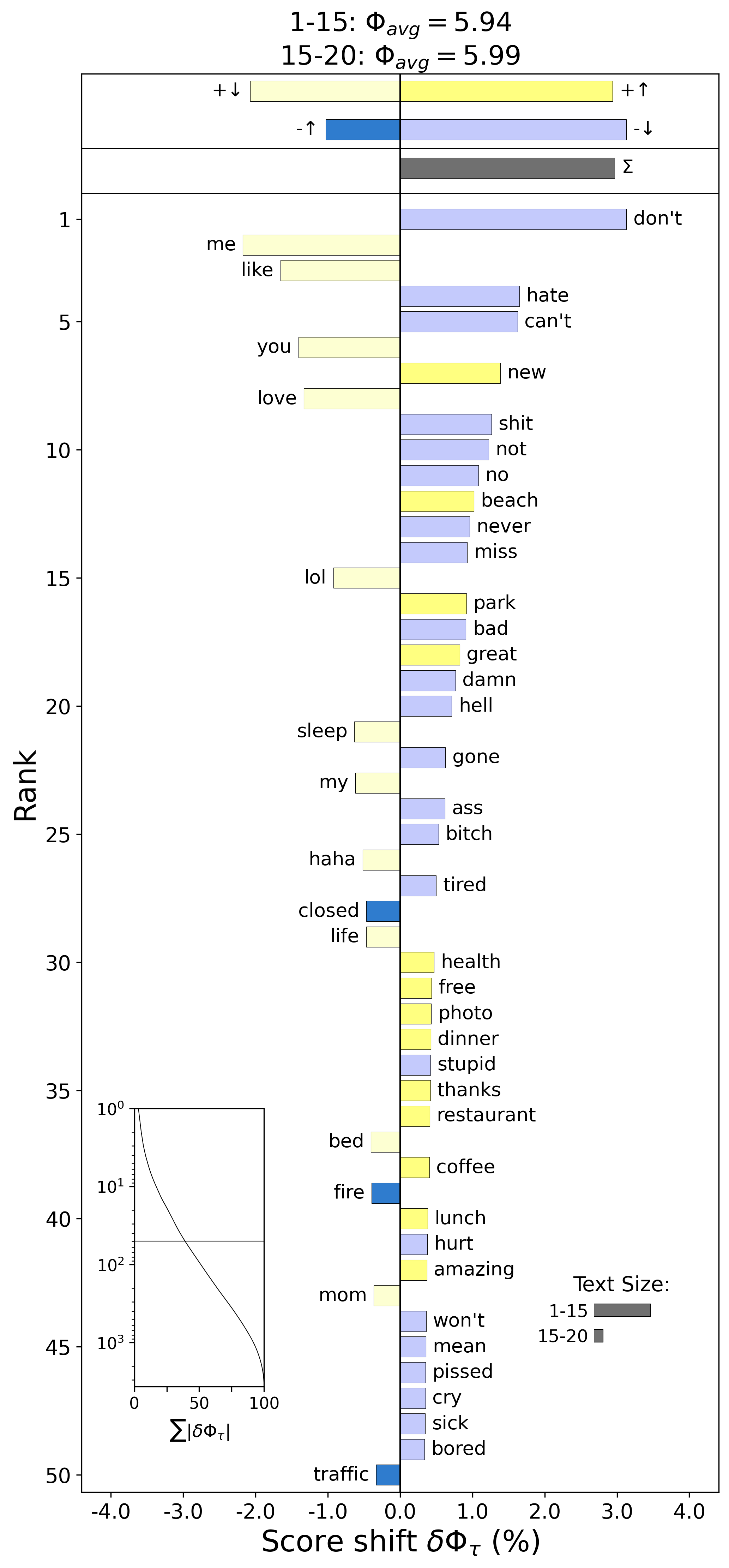}
  \end{minipage}%
  \hspace{\columnsep}%
  \begin{minipage}[c]{0.67\columnwidth}
    \caption[.]{
      \begin{textblock}
      \item
        Word-shift graph comparing word usage between lower- and higher-walkability block groups.
      \item
        Tweets from lower-walkability block groups ($1 \le \walkindex < \walkthreshold{}$) serve as the reference corpus
      \item
        and tweets from higher-walkability block groups ($\walkthreshold{} \le \walkindex \le 20$) as the comparison.
      \item
        Words are ranked by their percentage contribution to the difference in average sentiment;
      \item
        bar length gives that contribution,
      \item
        shown on the horizontal axis.
      \item
        Each word's contribution is measured relative to the average sentiment of the reference corpus,
      \item
        so a word counts as relatively positive or negative according to whether it scores above or below that average.
      \item
        Bars extending to the right identify words that raise the average sentiment of the higher-walkability corpus relative to the lower,
      \item
        and bars extending left do the reverse.
      \item
        Yellow bars mark words with happiness scores above 6
      \item
        and blue bars words below 4.
      \item
        A word's color and the side it falls on together identify how it contributes:
      \item
        A yellow bar to the right is a positive word used relatively more often in the higher-walkability corpus,
      \item
        whereas a blue bar to the right is a negative word used relatively less often.
      \item
        The four bars at the top give the total contribution of each of these four categories,
      \item
        labeled $+\!\uparrow$, $+\!\downarrow$, $-\!\uparrow$, and $-\!\downarrow$,
      \item
        with their sum beneath.
      \item
        Only three of the top 50 contributing words,
      \item
        \textit{closed},
      \item
        \textit{fire},
      \item
        and \textit{traffic},
      \item
        are relatively negative words that appear more often in the higher-walkability corpus.
      \item
        The lower-left inset shows how contributions accumulate across the ranked labMT words,
      \item
        with rank $\rank$ on a logarithmic scale.
      \item
        The gray bars at lower right compare the total number of words in the two corpora.
      \item
        As is customary,
      \item
        neutral words with happiness scores $4 \le \happiness \le 6$ were excluded before scoring.
      \item
        Average sentiment is \sentimentlow{} for the lower-walkability corpus
      \item
        and \sentimenthigh{} for the higher-walkability corpus.
      \end{textblock}
    }
    \label{fig:walkability.wordshift}
  \end{minipage}
\end{figure*}

\begin{textblock}
\item
  Fig.~\ref{fig:walkability.wordshift} shows the resulting word-shift graph comparing lower-walkability (scores 1--\walkthreshold{}) and higher-walkability (scores \walkthreshold{}--20) groups.
\item
  It ranks words by their absolute contribution to the difference in average sentiment between the two groups,
\item
  and the length of each bar gives that contribution.
\item
  Bars extending to the right raise the average sentiment of the higher-walkability corpus relative to the lower,
\item
  and bars extending to the left do the reverse.
\item
  Yellow bars are relatively positive words and blue bars relatively negative ones,
\item
  while the shade shows how usage differs:
\item
  bright bars are words used more often in the higher-walkability corpus,
\item
  and pale bars words used less often there.
\item
  So a bright yellow bar on the right is a positive word used more where walkability is high,
\item
  and a pale blue bar on the right is a negative word used less there;
\item
  both raise the higher-walkability average.
\item
  Pale yellow and bright blue bars, on the left, do the opposite.
\end{textblock}

\begin{textblock}
\item
  Higher sentiment in walkable neighborhoods (bins \walkthreshold{}--20) arose about equally from two sources (the two right-hand bars in the top panel of Fig.~\ref{fig:walkability.wordshift}):
\item
  The more frequent use of positive words associated with social activities and public spaces,
\item
  such as
\item
  ``park,''
\item
  ``beach,''
\item
  ``coffee,''
\item
  ``dinner,''
\item
  and ``restaurant,''
\item
  and the less frequent use of negatively connoted words
\item
  such as
\item
  ``don't,''
\item
  ``hate,''
\item
  ``can't,''
\item
  and ``shit.''
\item
  Conversely,
\item
  lower-walkability neighborhoods (bins 1--\walkthreshold{}) derived relatively greater positive sentiment from words centered on personal expression and informal communication,
\item
  such as
\item
  ``you,''
\item
  ``me,''
\item
  ``my,''
\item
  ``love,''
\item
  and ``mom.''
\end{textblock}

\subsection{Word frequencies vs.\ walkability}
\label{sec:walkability.word-frequencies-vs-walkability}

\begin{figure*}[t!]
  \centerfloat
  \includegraphics[width=\textwidth]{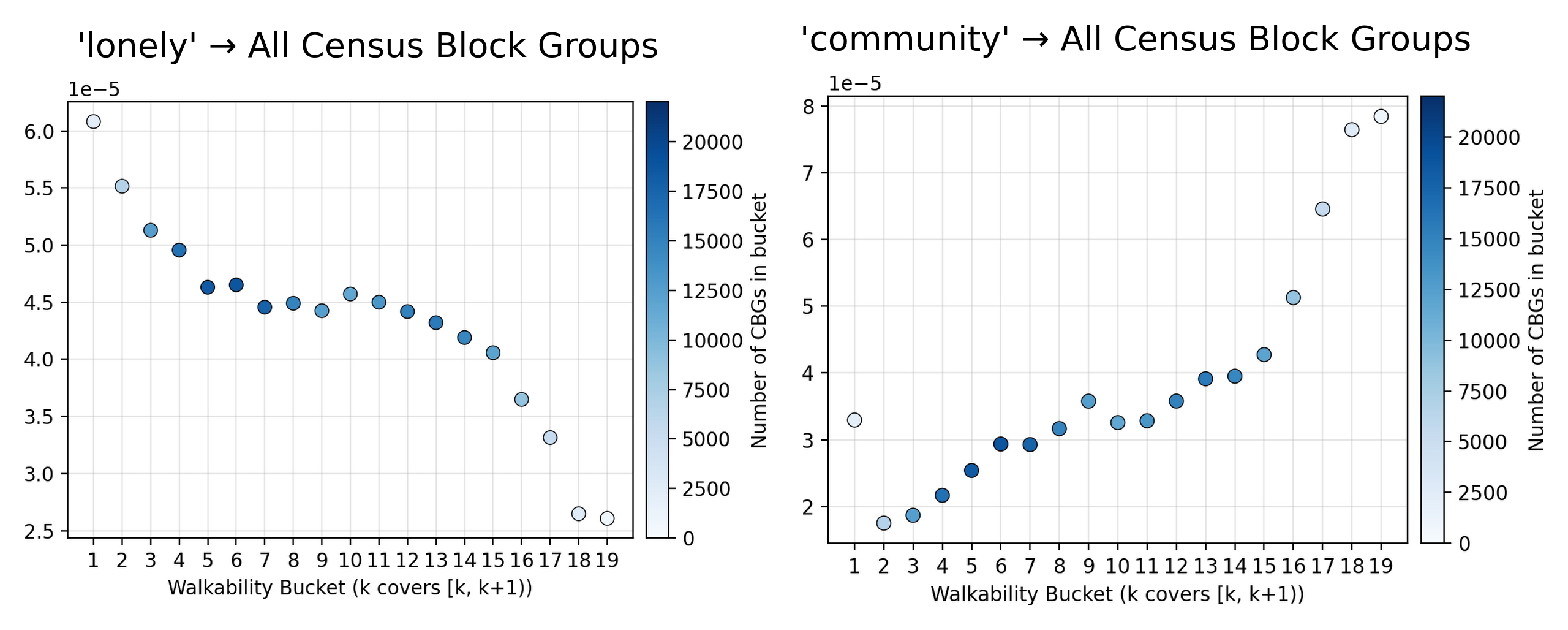}
  \caption[.]{
    \begin{textblock}
    \item
      Relative frequency of \textit{lonely} and \textit{community} across walkability bins.
    \item
      Frequency is each word's share of all words in the bin;
    \item
      bins are non-overlapping,
    \item
      $[k, k+1)$,
    \item
      with the final bin closed at $[19, 20]$.
    \item
      Marker color indicates the number of block groups contributing to each bin,
    \item
      so lightly shaded points rest on fewer observations.
    \item
      The two words move in opposite directions:
    \item
      \textit{lonely} declines from $6.1 \times 10^{-5}$ in the least walkable bin to $2.6 \times 10^{-5}$ in the most walkable,
    \item
      while \textit{community} rises from $3.3 \times 10^{-5}$ to $7.8 \times 10^{-5}$.
    \item
      Equivalent panels split by urban,
    \item
      suburban,
    \item
      and rural block groups
    \item
      appear in the Appendix (Fig.~\protect\ref{fig:walkability.si-lonely-community-regional}).
    \end{textblock}
    }
      \label{fig:walkability.lonely-community}
\end{figure*}

\begin{textblock}
\item
  The word-shift graphs revealed patterns in the language contributing to the sentiment in low-walkability areas and high-walkability areas.
\item
  Specifically,
\item
  words related to public spaces are more prevalent in high-walkability areas,
\item
  while personal and home-related words are more prevalent in low-walkability areas.
\item
  While these are valuable insights,
\item
  the Shifterator is limited in only being able to compare two corpora,
\item
  which in our case are areas with walkability indices 1--\walkthreshold{} and \walkthreshold{}--20.
\item
  For an in-depth analysis,
\item
  we explore how the frequency of specific words that are featured in the Shifterator changed across varying walkability levels.
\item
  For each bin,
\item
  we calculated frequency as the proportion of all words in tweets from that bin that matched a given target word.
\item
  Fig.~\ref{fig:walkability.lonely-community} shows two representative examples:
\item
  \textit{lonely} and \textit{community}.
\item
  \textit{Lonely} was negatively correlated with walkability
\item
  while \textit{community} showed a positive correlation.
\item
  These patterns held across urban,
\item
  suburban,
\item
  and rural block groups,
\item
  though the curves are noisier where few block groups contribute;
\item
  the corresponding regional breakdowns are available in the Appendix (Fig.~\ref{fig:walkability.si-lonely-community-regional}).
\end{textblock}

\begin{textblock}
\item
  These representative patterns were indicative of broader linguistic trends associated with walkability.
\item
  Words linked to social connectedness
\item
  (e.g., \textit{community}, \textit{social}, \textit{party}, \textit{neighborhood})
\item
  generally increased in relative frequency as walkability increased,
\item
  while those suggesting isolation or loneliness
\item
  (e.g., \textit{alone}, \textit{nobody}, \textit{lonely})
\item
  tended to decline.
\item
  Notably,
\item
  words directly related to close personal relationships
\item
  (e.g., \textit{friends}, \textit{mom}, \textit{dad}, and \textit{family})
\item 
  and religious words
\item
  (e.g., \textit{god}, \textit{jesus}, \textit{pray})
\item
  became less common in more walkable areas.
\item
  Other consistent patterns included the increased use of words relating to activities,
\item
  destinations,
\item
  and culture
\item
  (e.g., \textit{music}, \textit{festival}, \textit{restaurant}, \textit{cafe})
  as walkability increased.
\item
  Detailed frequency plots for additional words are provided in the Appendix (Fig.~\ref{fig:walkability.si-further-words}).
\end{textblock}

\begin{textblock}
\item
    Evaluative and emotional language was more positive in the most walkable block groups (walkability 15 and above).
\item
  Of the 56 evaluative and emotion words we plotted,
\item
  51 were less common there than elsewhere if negative, and more common if positive,
\item
  whether frequency is measured among all words or among sentiment-scored words;
\item
  the positive words \textit{happy} and \textit{love} were instead less common there,
\item
  and \textit{angry}, \textit{nice} and \textit{wow} changed too little for their direction to hold under both measures
\item
  (Figs.~\ref{fig:walkability.lonely-community} and~\ref{fig:walkability.si-further-words}--\ref{fig:walkability.si-emotion-words}).
\item
  Negative adjectives such as \textit{bad}, \textit{stupid} and \textit{worst} declined,
\item
  as did words for negative emotions such as \textit{sad}, \textit{scared}, \textit{worried}, \textit{lonely} and \textit{crying},
\item
  while positive adjectives such as \textit{great}, \textit{amazing}, \textit{lovely}, \textit{brilliant} and \textit{talented} rose.
\item
  As with sentiment itself,
\item
  these changes were concentrated in the most walkable block groups;
\item
  across the lower range,
\item
  several negative words, such as \textit{annoying}, \textit{ugly} and \textit{weak}, became more common before falling.
\item
  Across the whole lexicon,
\item
  positive words were 20 to 31 percentage points more likely than negative words to be more common in walkable areas,
\item
  at every frequency level.
\end{textblock}

\begin{textblock}
\item
  The words that run against this pattern point to a second, broader shift.
\item
  The most common positive words that become rarer in walkable areas are personal and conversational,
\item
  such as \textit{you}, \textit{me}, \textit{my}, \textit{lol}, \textit{love}, \textit{happy}, \textit{home} and \textit{mom}.
\item
  This is consistent with the decline in personal and home-oriented language noted above,
\item
  and it accounts for the two exceptions among the words we plotted.
\item
  The most common negative words that become more frequent, meanwhile,
\item
  mostly concern events, the news and city life,
\item
  such as \textit{fire}, \textit{traffic}, \textit{accident}, \textit{killed}, \textit{court} and \textit{hospital},
\item
  rather than evaluation or emotion.
\item
    This suggests that the decline in negativity in walkable areas lies in how people evaluate and feel,
\item
  rather than in the subjects they discuss.
\end{textblock}

\section{Discussion and conclusion}
\label{sec:walkability.discussion}

\begin{textblock}
\item
  We used a national corpus of $\sim$\numtweetsapprox{} geolocated tweets (with $\sim$\numwords{} words)
\item
  linked to census block groups in the US and the EPA's National Walkability Index
\item
  to examine how neighborhood walkability relates to expressed sentiment and everyday language.
\item
  Across the full distribution of US neighborhoods,
\item
  average Twitter sentiment is modestly but meaningfully higher in more walkable places,
\item
  with a threshold-like rise beginning around a walkability index of $\sim$\walkthreshold{}
\item
  (overall $\corr \approx \corrall{}$;
\item
  among block groups above walkability level \walkthreshold{}, $\corr \approx \corrhigh{}$).
\item
  Moving beyond the aggregate pattern,
\item
  word-level analyses---via a pairwise word-shift (Shifterator) and frequency-walkability curves---identify concrete terms that become more or less common as walkability increases,
\item
  clarifying the linguistic mechanisms underlying the sentiment differences.
\end{textblock}

\begin{textblock}
\item
  Our descriptive checks establish a coherent empirical frame.
\item
  CBG populations are right-skewed with a median size near \medianblockgrouppopulation{} residents;
\item
  the distribution of walkability is bimodal;
\item
  and tweet volumes by walkability mirror that distribution.
\item
  ``Ground-truth'' transportation words behave as expected across bins
\item
  (\textit{car} becomes rarer,
\item
  and \textit{bus} more common,
\item
  in the most walkable areas),
\item
  supporting face validity of both the walkability measure and the geotagged Twitter signal.
\end{textblock}

\begin{textblock}
\item
  At the aggregate level,
\item
  sentiment remains nearly flat from walkability indices 1--\walkthreshold{}
\item
  and increases for \walkthreshold{}--20.
\item
  The pattern is robust to finer binning
\item
  and persists after adjusting for gross activity density and the share of low-wage workers,
\item
  indicating that the rise is not an artifact of bin choice or simple compositional confounding.
\item
  We do not assert causality,
\item
  but the consistency of the threshold-like relationship motivates closer examination of how urban form and amenity mixes might jointly shape day-to-day experience
\item
  once a minimum level of walkability is reached.
\end{textblock}

\begin{textblock}
\item
  The word-shift comparison between lower- (1--\walkthreshold{}) and higher-walkability (\walkthreshold{}--20) neighborhoods shows that the higher sentiment of walkable areas arises about equally from
\item
  words tied to public spaces and shared activities
\item
  (e.g., \textit{park}, \textit{beach}, \textit{coffee}, \textit{restaurant})
\item
  and from the relative absence of negative terms
\item
  (e.g., \textit{don't}, \textit{hate}, common expletives).
\item
  In lower-walkability areas,
\item
  contributions are stronger from personal and home-oriented language
\item
  (e.g., \textit{you}, \textit{me}, \textit{my}, \textit{mom}),
\item
  reflecting a linguistic emphasis on domestic and individual spheres.
\item
  Frequency--walkability curves (Fig.~\ref{fig:walkability.lonely-community} and Figs.~\ref{fig:walkability.si-lonely-community-regional}--\ref{fig:walkability.si-further-words}) corroborate these mechanisms across the full spectrum:
\item
  \textit{community} rises with walkability while \textit{lonely} falls,
\item
  and broader classes show similar behavior---social-connectedness and destination/activity words increase;
\item
  family-,
\item
  sleep-,
\item
  and religious terms decline.
  \item
  Evaluative and emotional language shifts the same way:
\item
  for nearly all the evaluative and emotion words we examined,
\item
  negative ones become rarer and positive ones more common in the most walkable block groups
\item
  (Figs.~\ref{fig:walkability.si-negative-words}--\ref{fig:walkability.si-emotion-words}).
\item
  This matters because it shows that the rise in sentiment is not confined to the vocabulary of places and amenities
\item
  (\textit{park}, \textit{coffee}, \textit{restaurant})
\item
  that walkable neighborhoods might be expected to produce;
\item
  it extends to the words people use to judge things and to express distress.
\item
  It is accompanied by a broader shift away from personal, domestic and conversational language,
\item
  which is why even \textit{happy} and \textit{love} become rarer,
\item
  while the negative words that grow more common concern events and city life rather than judgment or feeling.
\item
  Notably,
\item
  \textit{friend} and \textit{friends} decrease with walkability,
\item
  contrary to initial expectations,
\item
  suggesting that the public-space language of ``community'' does not map one-to-one onto references to close personal ties.
\item
  This tension is a salient target for future work.
\end{textblock}

\begin{textblock}
\item
  \textbf{Limitations.}
\item
  Twitter users are not representative of the general population;
\item
  platform demographics skew younger and more urban~\cite{duggan2013a},
\item
  and only a small fraction of tweets are geotagged.
\item
  Users who enable precise location sharing may differ systematically from those who do not,
\item
  so the geotagged corpus is a non-random subset of Twitter activity.
\item
  Lexicon-based sentiment measurements ignore context,
\item
  irony,
\item
  and polysemy,
\item
  and are 
  reliable only at scale, 
  typically requiring hundreds of words.
\item
  The EPA index is rank-based and relative;
\item
  it captures built-environment correlates rather than lived walkability directly,
\item
  and there is potential temporal mismatch between the 2013--2015 tweets and the year of the walkability data.
\item
  Unobserved confounding
\item
  (e.g., tourism, college towns, policing, regional culture, third-place density),
\item
  spatial dependence across neighboring CBGs,
\item
  and ecological fallacy
\item
  remain concerns.
\item
  Finally,
\item
  platform dynamics have changed since our study window;
\item
  although our data precede recent shifts,
\item
  evolving user bases and access policies complicate generalizability and replication.
\end{textblock}

\begin{textblock}
\item
  \textbf{Future work.}
\item
  Several extensions can strengthen inference and scope:
\item
  (i) causal or quasi-experimental designs
\item
  (e.g., difference-in-differences around transit openings, street redesigns, or zoning changes; spatial panel models; instrumental variables);
\item
  (ii) heterogeneity analyses by region,
\item
  metro type,
\item
  and socioeconomic strata;
\item
  (iii) integration with complementary data
\item
  (surveys of well-being and social capital, mobility traces, third-place inventories, crime, noise/air quality);
\item
  (iv) richer language models
\item
  (contextual embeddings, topic modeling, sarcasm detection)
\item
  alongside lexicons to capture nuance;
\item
  (v) multilingual and cross-platform replication to broaden demographics;
\item
  and (vi) observing the influence of a permanent relocation from one walkability location to another~\cite{althoff2025a}.
\item
  Another important direction is to examine whether the apparent sentiment benefits of walkability reflect tourists' linguistic footprints in walkable districts,
\item
  where visitors might disproportionately contribute happier tweets,
\item
  rather than the day-to-day experiences of residents.
\item
  Taken together,
\item
  our findings add population-scale,
\item
  language-based evidence that urban form is associated not only with average sentiment,
\item
  but also with the kinds of activities and places people talk about---evidence that can complement surveys and field studies in the ongoing effort to design more vibrant,
\item
  connected,
\item
  and healthy neighborhoods.
\end{textblock}

\section{Availability of data and materials}
\label{sec:walkability.data-availability}

\begin{textblock}
\item
  The Smart Location Database and National Walkability Index are publicly available from the EPA at
  \url{https://www.epa.gov/smartgrowth/smart-location-mapping}.
\item
  The 2014 index used in this study was computed from the 2014 Smart Location Database using the procedure described in Sec.~\ref{sec:walkability.methods};
\item
  the reconstruction and the resulting per-block-group index values will be included in the deposited archive.
\end{textblock}

\begin{textblock}
\item
  The tweet corpus cannot be redistributed under the platform's terms of service.
\item
  All analyses reported here depend only on derived aggregates,
\item
  which contain no individual tweet texts
\item
  and will be deposited:
\item
  (i) a per-block-group table giving
\item
  mean sentiment,
\item
  sentiment standard deviation,
\item
  tweet count,
\item
  total word count,
\item
  and unique word count
\item
  for each of the \numblockgroupsanalyzed{} census block groups with at least one geolocated tweet;
\item
  and (ii) aggregated word-frequency tables for the lower- and higher-walkability corpora compared in Fig.~\ref{fig:walkability.wordshift}.
\end{textblock}

\begin{textblock}
\item
  Analysis code sufficient to reproduce the reported correlations, the regressions in Table~\ref{tab:walkability.regression}, and Figs.~\ref{fig:walkability.distributions} and~\ref{fig:walkability.sentiment-vs-walkability} from the deposited aggregates and the public Smart Location Database will be included in the archive,
\item
  together with the two aggregated word tables underlying Fig.~\ref{fig:walkability.wordshift},
\item
  from which its values can be recomputed.
\item
  The upstream collection pipeline---tweet retrieval,
\item
  geotagging,
\item
  and block-group aggregation---will be provided as-is.
\item
  The word-frequency curves in Fig.~\ref{fig:walkability.lonely-community} and Figs.~\ref{fig:walkability.si-car-bus} and~\ref{fig:walkability.si-lonely-community-regional}--\ref{fig:walkability.si-emotion-words} were computed from per-bin word tables,
\item
  which will not be part of the deposited data.
\end{textblock}
\section*{Use of AI tools}
\label{sec:walkability.ai-use}

\begin{textblock}
\item
  Large language model (LLM) assistants were used in this work.
\item
  ChatGPT (OpenAI) and Claude (Anthropic) wrote much of the code for data processing and analysis,
\item
  including filtering geolocated tweets to the United States,
\item
  assigning them to census block groups,
\item
  aggregating word counts and sentiment by block group,
\item
  merging in the walkability index,
\item
  the statistical analyses,
\item
  the word-shift graphs,
\item
  and the figures;
\item
  the first author reviewed all code before running it and validated its output.
\item
  Claude was also used to check numbers and references,
\item
  and to help develop ideas and to suggest edits for parts of the text,
\item
  which the authors reviewed and revised.
\item
  The authors take full responsibility for the manuscript.
\end{textblock}

\section*{Acknowledgments}

We acknowledge support from MassMutual, National Science Foundation Award \#2242829 (Science of Online Corpora, Knowledge, and Stories), and a philanthropic gift from an anonymous source.

\clearpage

\addcontentsline{toc}{section}{References}

\bibliography{\filenamebase}

\clearpage

\onecolumn

\appendix
\section{Appendix}
\suppressfloats[t]

\setcounter{page}{1}
\renewcommand{\thepage}{A\arabic{page}}
\renewcommand{\thefigure}{A\arabic{figure}}
\renewcommand{\thetable}{A\arabic{table}}
\setcounter{figure}{0}
\setcounter{table}{0}

\renewcommand{\thesection}{A\arabic{section}}
\setcounter{section}{0}

\begin{figure*}[!htb]
  \centerfloat
  \includegraphics[width=1.1\textwidth]{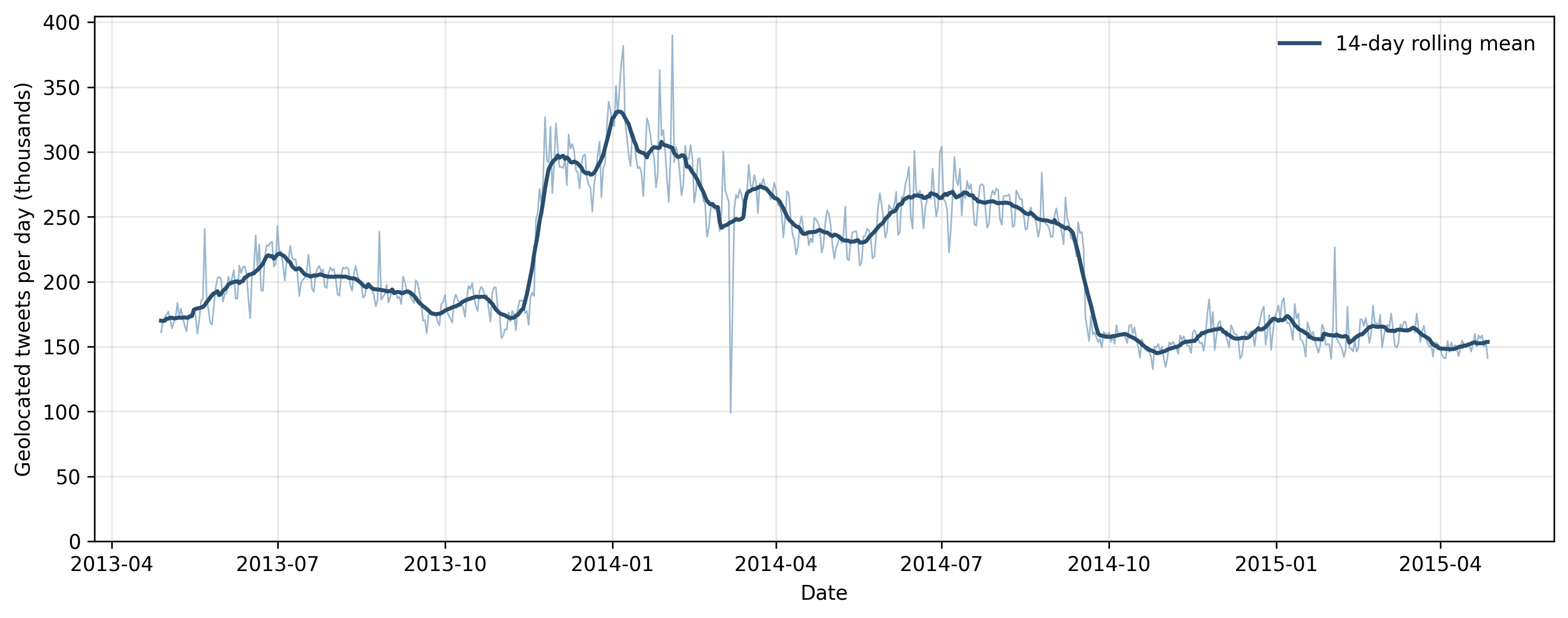}
  \caption[.]{
    \begin{textblock}
    \item
    Geolocated tweet volume over the study window,
    \item
    \studystartdate{} to \studyenddate{}.
    \item
    The light line shows daily counts of geolocated tweets assigned to census block groups;
    \item
    the dark line is a 14-day rolling mean.
    \item
    The series totals \numtweetsdaily{} tweets,
    \item
    3.4\% more than the \numtweetsexact{} in the analyzed corpus.
    \end{textblock}
  }
  \label{fig:walkability.si-tweet-volume}
\end{figure*}

\begin{figure*}[!htb]
  \centerfloat
  \includegraphics[width=1.1\textwidth]{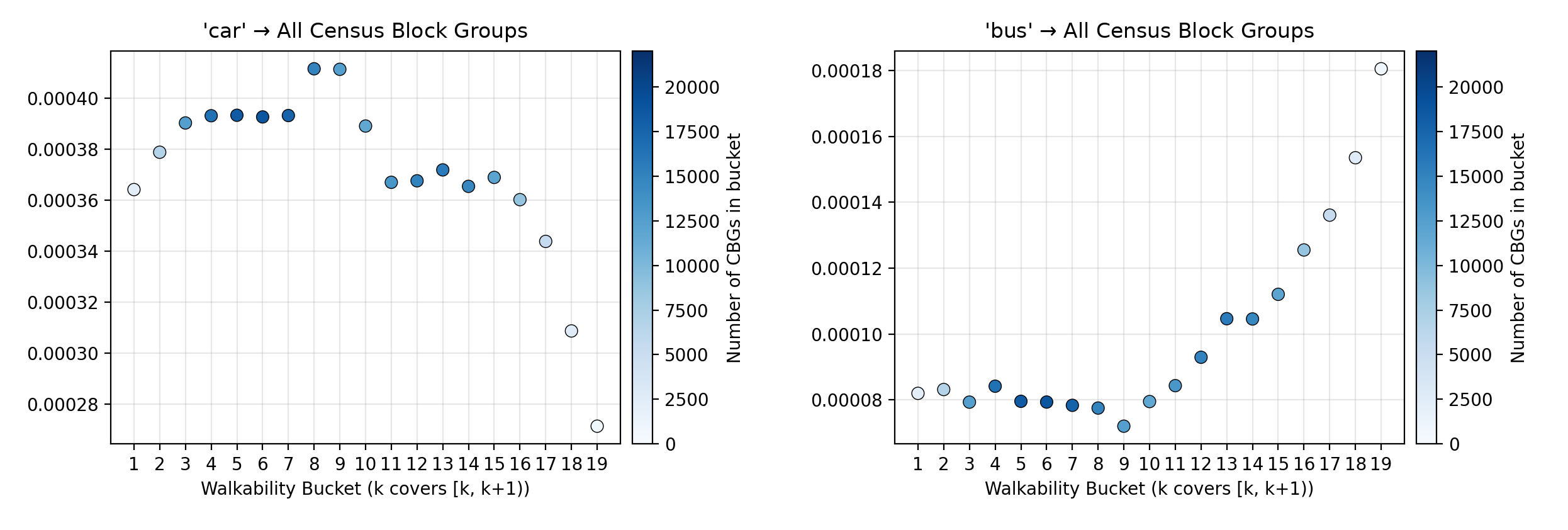}
  \caption[.]{
    \begin{textblock}
    \item
    Relative frequency of \textit{car} and \textit{bus} across walkability bins for all block groups.
    \item
    Frequency is each word's share of all words in the bin;
    \item
    bins are non-overlapping,
    \item
    $[k, k+1)$,
    \item
    with the final bin closed at $[19, 20]$.
    \item
    Marker color indicates the number of block groups in each bin.
    \item
    \textit{Car} peaks in moderately walkable block groups
    \item
    and falls sharply in the most walkable;
    \item
    \textit{bus} is roughly flat across most of the range
    \item
    and rises steeply in the most walkable.
    \end{textblock}
  }
  \label{fig:walkability.si-car-bus}
\end{figure*}

\begin{figure*}[!htb]
  \centerfloat
  \includegraphics[width=1.1\textwidth]{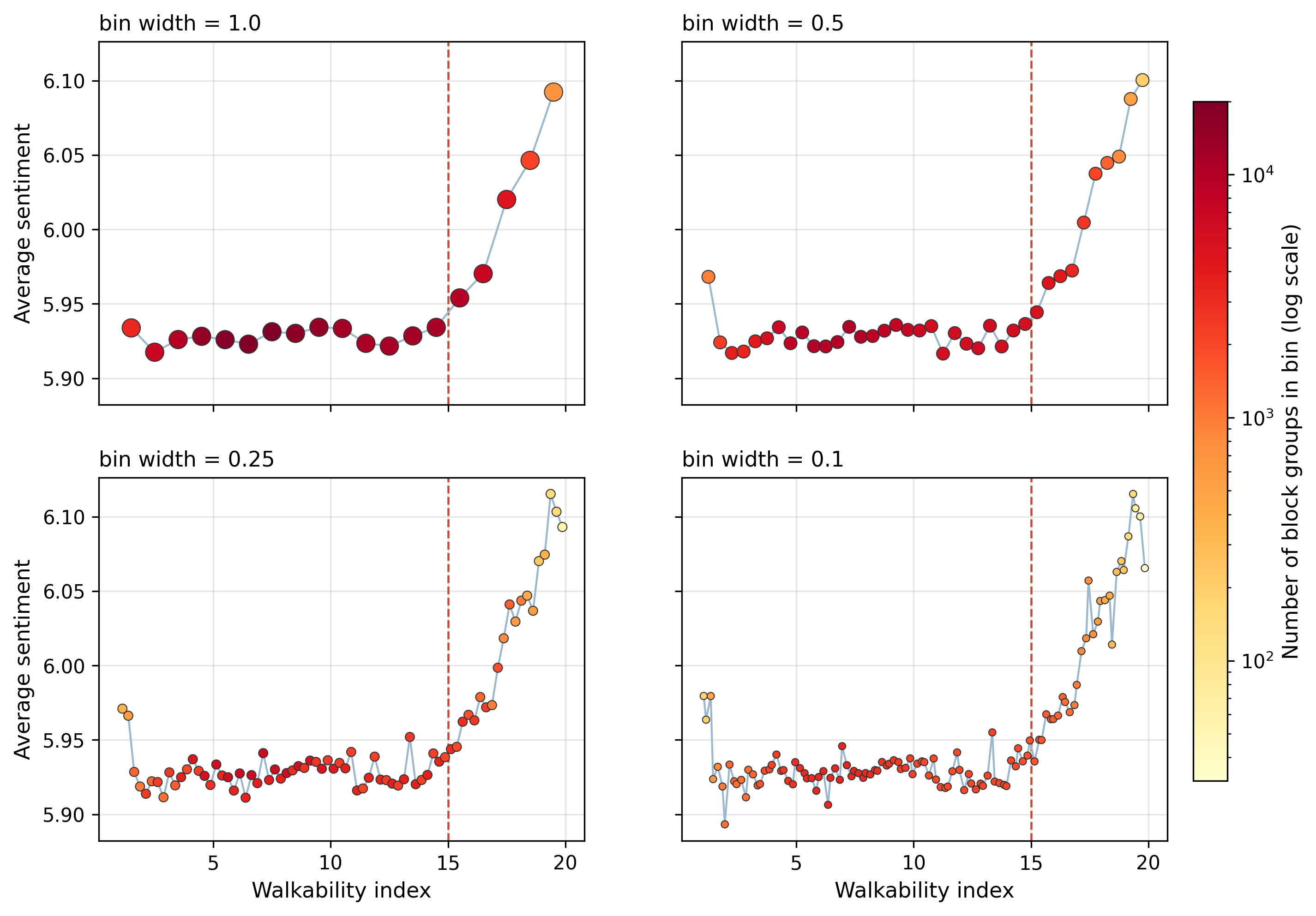}
  \caption[.]{
    \begin{textblock}
    \item
    Average sentiment by walkability bin at four bin widths:
    \item
    1.0,
    \item
    as in Fig.~\protect\ref{fig:walkability.sentiment-vs-walkability},
    \item
    then 0.5,
    \item
    0.25,
    \item
    and 0.1.
    \item
    Each point is the average sentiment of all words contributed by block groups in that bin,
    \item
    with each block group weighted by the number of words it supplies;
    \item
    bins with fewer than 30 block groups are omitted.
    \item
    Marker color shows block groups per bin on a logarithmic scale shared by all four panels.
    \item
    The dashed line marks walkability \walkthreshold{}.
    \item
    At every width,
    \item
    sentiment is flat below \walkthreshold{}
    \item
    and rises above it.
    \end{textblock}
  }
  \label{fig:walkability.si-sentiment-bin-widths}
\end{figure*}

\begin{table*}[!htb]
  \centering
  \renewcommand{\arraystretch}{1.2}
  \setlength{\tabcolsep}{9pt}
  \caption[.]{
    \begin{textblock}
    \item
    Correlation between walkability and sentiment across census block groups under alternative weightings,
    \item
    for all block groups and separately below and above walkability \walkthreshold{}.
    \item
    The tweet-weighted Pearson correlation is the one reported in the main text,
    \item
    shown with its 95\% bootstrap confidence interval.
    \item
    Word-weighted correlations weight each block group by its number of words,
    \item
    unweighted correlations count every block group equally,
    \item
    and the rank (Spearman) correlation is also unweighted.
    \item
    Above \walkthreshold{} the correlation is positive in every version;
    \item
    the overall correlation is positive only when block groups are weighted by their volume of tweets or words.
    \end{textblock}
  }
  \label{tab:walkability.si-correlations}
  \medskip
  \begin{tabular}{lccc}
    \hline\noalign{\vskip 3pt}
    & All block groups & $\walkindex < \walkthreshold{}$ & $\walkindex \ge \walkthreshold{}$ \\
    & ($n = \numblockgroupsanalyzed{}$) & ($n = \numblockgroupslow{}$) & ($n = \numblockgroupshigh{}$) \\[3pt]
    \hline\noalign{\vskip 3pt}
    Pearson, tweet-weighted (main text) & $0.13$\quad$[0.12, 0.14]$ & $-0.01$\quad$[-0.02, 0.01]$ & $0.28$\quad$[0.26, 0.31]$ \\
    Pearson, word-weighted              & $0.15$  & $0.01$  & $0.28$ \\
    Pearson, unweighted                 & $-0.01$ & $-0.06$ & $0.17$ \\
    Spearman (rank), unweighted         & $-0.02$ & $-0.07$ & $0.15$ \\[3pt]
    \hline
  \end{tabular}
\end{table*}

\begin{figure*}[!htb]
  \centerfloat
  \includegraphics[width=1.1\textwidth]{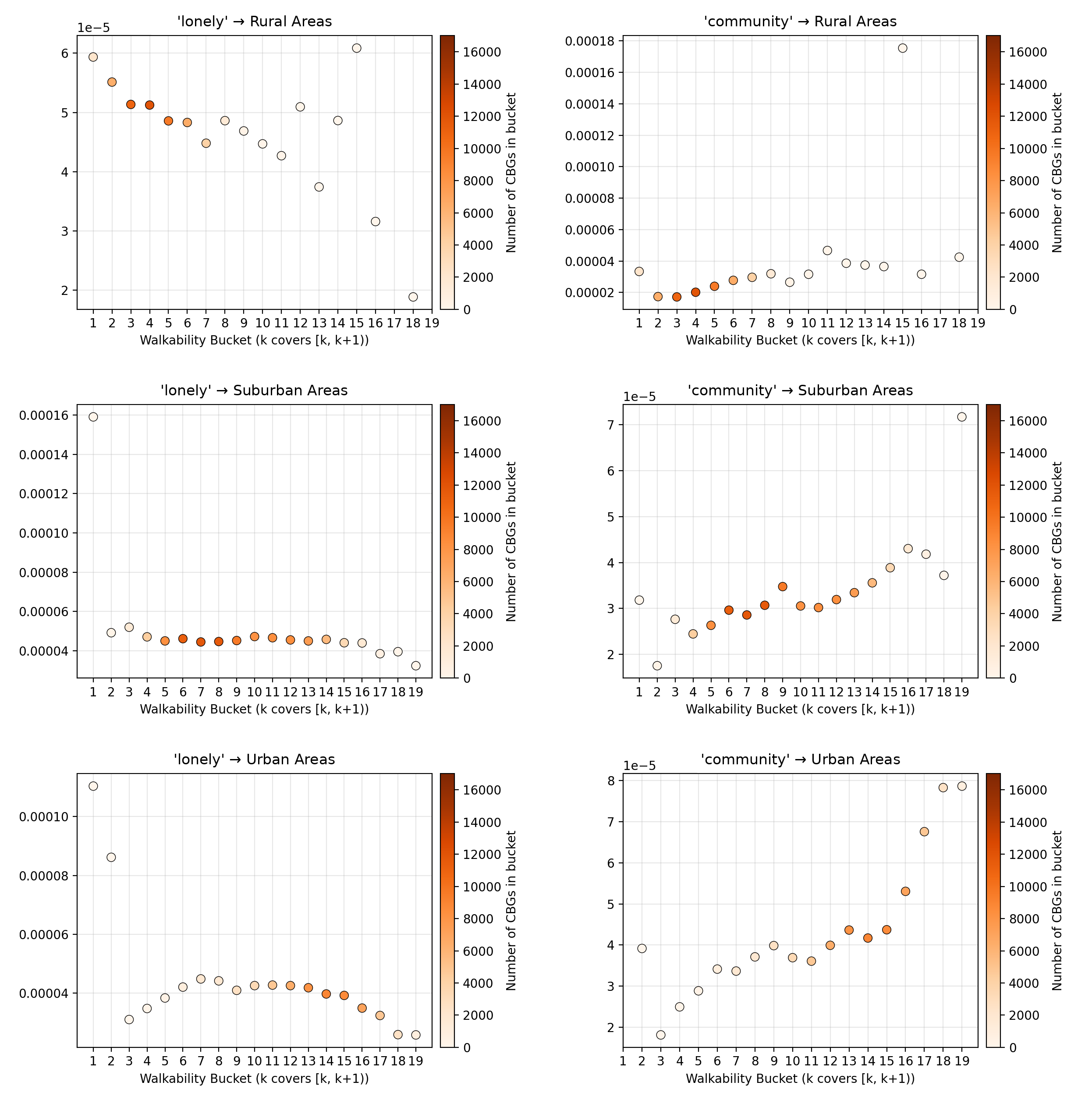}
  \caption[.]{
    \begin{textblock}
    \item
    Relative frequency of \textit{lonely} and \textit{community} across walkability bins,
    \item
    separately for rural,
    \item
    suburban,
    \item
    and urban block groups,
    \item
    classified by gross activity density (jobs and housing units per acre of land not protected from development; variable D1D in the Smart Location Database) as
    \item
    rural (below 0.5),
    \item
    suburban (0.5 to 6),
    \item
    or urban (6 or above).
    \item
    Frequency,
    \item
    bins,
    \item
    and marker color
    \item
    are as in Fig.~\protect\ref{fig:walkability.lonely-community}.
    \item
    The decline in \textit{lonely} and rise in \textit{community} hold in each setting,
    \item
    though the curves are noisier where few block groups contribute,
    \item
    especially in rural areas at high walkability.
    \end{textblock}
  }
  \label{fig:walkability.si-lonely-community-regional}
\end{figure*}

\begin{figure*}[!htb]
  \centerfloat
  \includegraphics[width=1.1\textwidth]{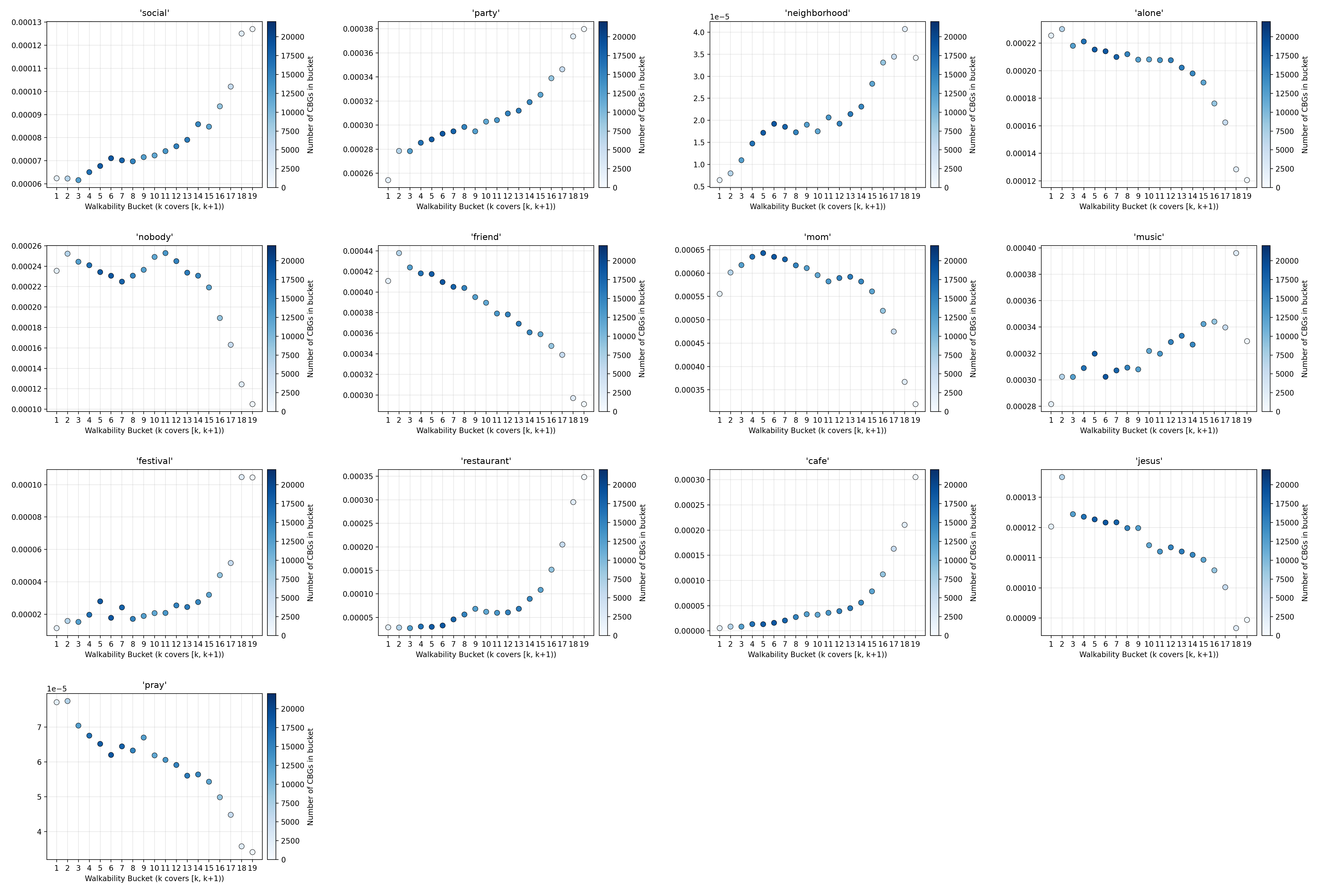}
  \caption[.]{
    \begin{textblock}
    \item
    Relative frequency across walkability bins for thirteen further words,
    \item
    for all block groups.
    \item
    These are the words named in the main text's discussion of word frequencies for which frequency plots are available,
    \item
    grouped as there:
    \item
    social connectedness (\textit{social}, \textit{party}, \textit{neighborhood}),
    \item
    isolation (\textit{alone}, \textit{nobody}),
    \item
    close relationships and family (\textit{friend}, \textit{mom}),
    \item
    activities and culture (\textit{music}, \textit{festival}, \textit{restaurant}, \textit{cafe}),
    \item
    and religion (\textit{jesus}, \textit{pray}).
    \item
    Frequency,
    \item
    bins,
    \item
    and marker color
    \item
    are as in Fig.~\protect\ref{fig:walkability.lonely-community}.
    \end{textblock}
  }
  \label{fig:walkability.si-further-words}
\end{figure*}

\begin{figure*}[!htb]
  \centerfloat
  \includegraphics[width=1.1\textwidth]{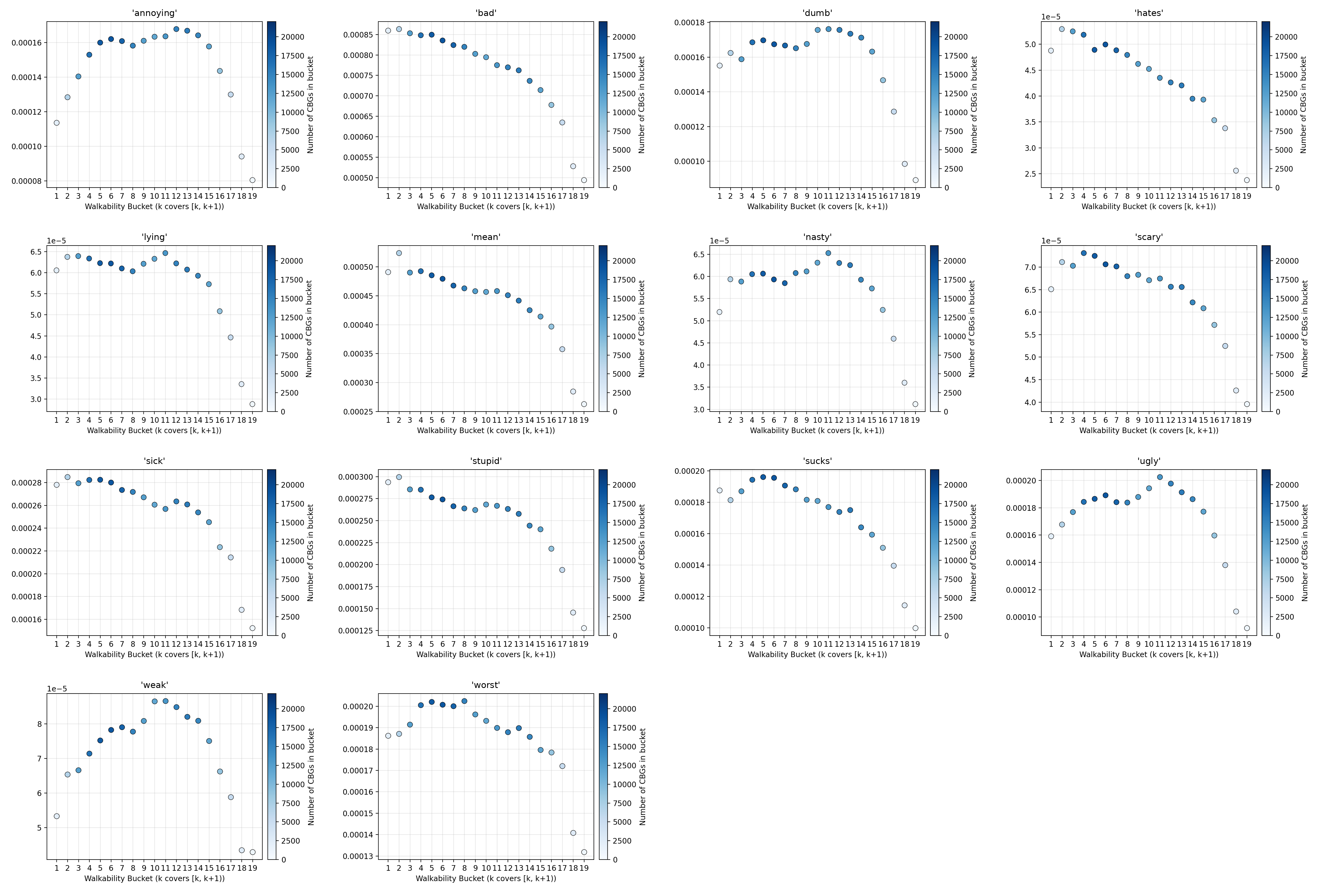}
  \caption[.]{
    \begin{textblock}
    \item
    Relative frequency across walkability bins for negative evaluative words,
    \item
    for all block groups.
    \item
    With Figs.~\protect\ref{fig:walkability.si-positive-words} and~\protect\ref{fig:walkability.si-emotion-words},
    \item
    these are all the evaluative and emotion words among our frequency plots,
    \item
    which were made for words of interest, including several with large contributions to Fig.~\protect\ref{fig:walkability.wordshift};
    \item
    \textit{lonely}, \textit{alone} and \textit{nobody} appear in Figs.~\protect\ref{fig:walkability.lonely-community} and~\protect\ref{fig:walkability.si-further-words}.
    \item
    Every word shown here is less common in the higher-walkability corpus of Fig.~\protect\ref{fig:walkability.wordshift} than in the lower.
    \item
    Frequency,
    \item
    bins
    \item
    and marker color
    \item
    are as in Fig.~\protect\ref{fig:walkability.lonely-community}.
    \end{textblock}
  }
  \label{fig:walkability.si-negative-words}
\end{figure*}

\begin{figure*}[!htb]
  \centerfloat
  \includegraphics[width=1.1\textwidth]{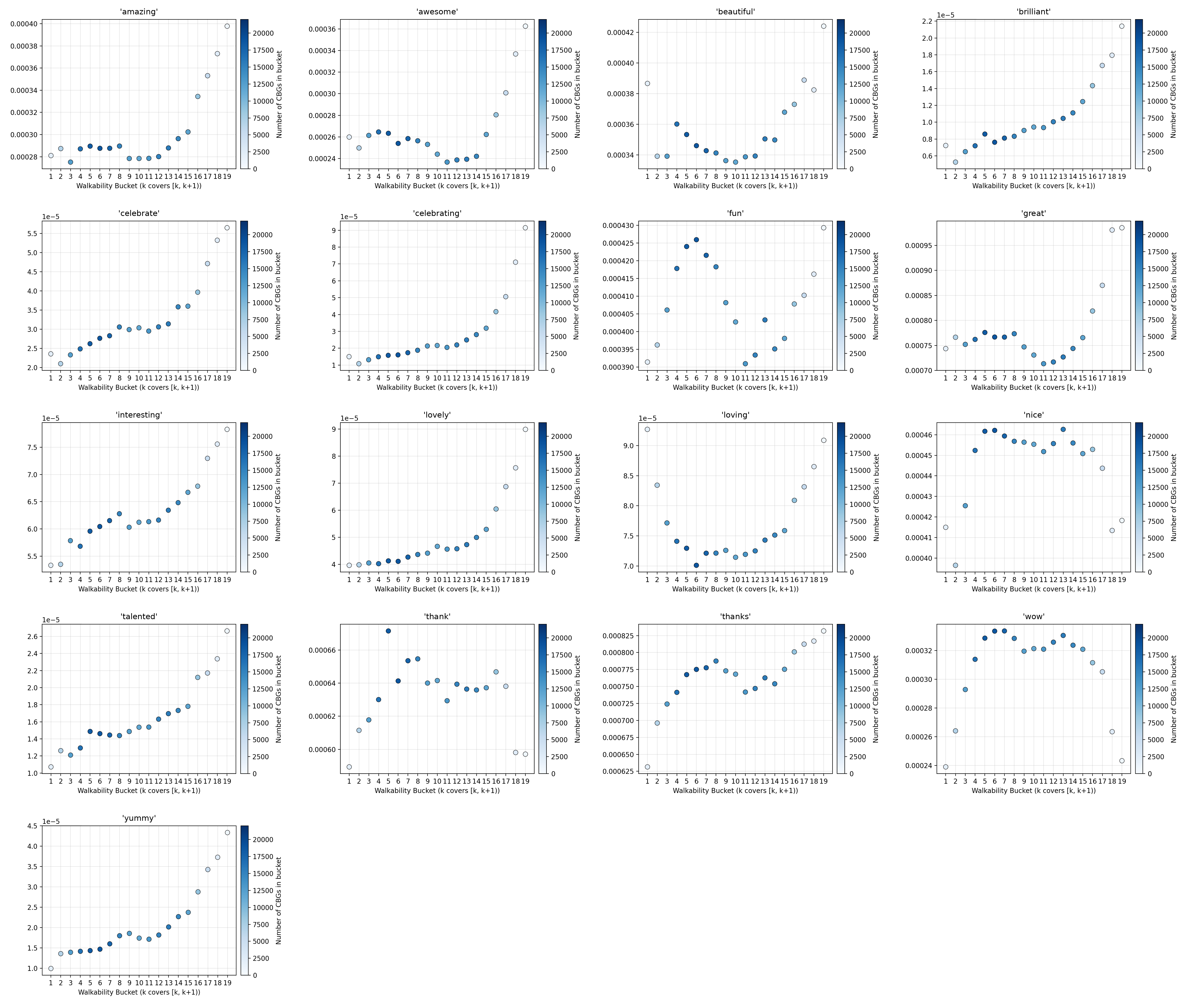}
  \caption[.]{
    \begin{textblock}
    \item
    Relative frequency across walkability bins for positive evaluative words,
    \item
    for all block groups.
    \item
    All but two are more common in the higher-walkability corpus of Fig.~\protect\ref{fig:walkability.wordshift} than in the lower,
    \item
    though for \textit{fun} and \textit{thank} the difference is under 1\% on this figure's measure, too small to see here;
    \item
    \textit{nice} and \textit{wow} change too little for their direction to hold under both measures of frequency described in the main text.
    \item
    Frequency,
    \item
    bins
    \item
    and marker color
    \item
    are as in Fig.~\protect\ref{fig:walkability.lonely-community}.
    \end{textblock}
  }
  \label{fig:walkability.si-positive-words}
\end{figure*}

\begin{figure*}[!htb]
  \centerfloat
  \includegraphics[width=1.1\textwidth]{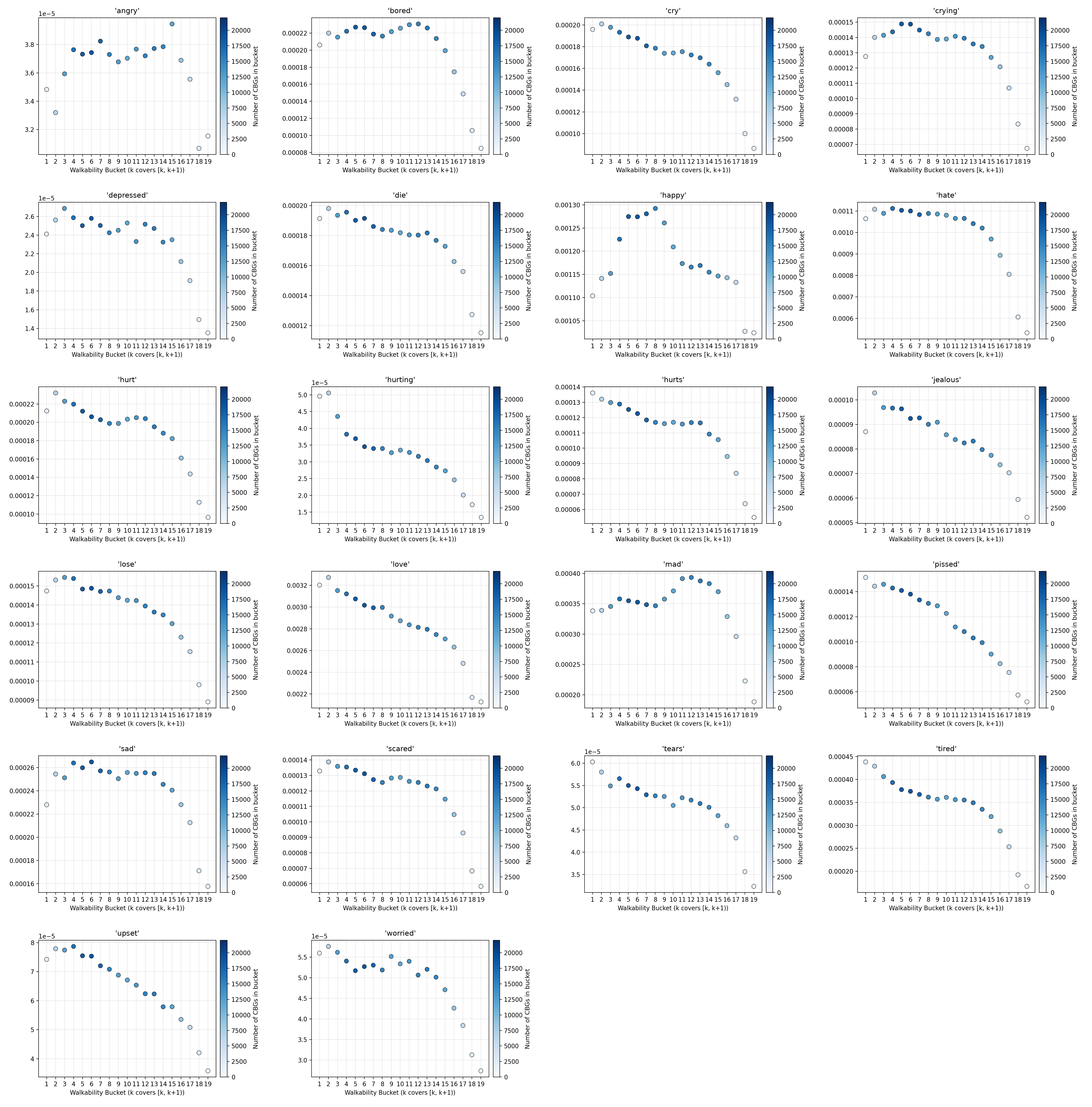}
  \caption[.]{
    \begin{textblock}
    \item
    Relative frequency across walkability bins for emotion words,
    \item
    for all block groups.
    \item
        Nineteen of the twenty negative words are less common in the higher-walkability corpus of Fig.~\protect\ref{fig:walkability.wordshift} than in the lower;
    \item
    \textit{angry} changes too little for its direction to hold under both measures of frequency described in the main text.
    \item
    The two positive words, \textit{happy} and \textit{love}, are also less common in the higher-walkability corpus.
    \item
    Frequency,
    \item
    bins
    \item
    and marker color
    \item
    are as in Fig.~\protect\ref{fig:walkability.lonely-community}.
    \end{textblock}
  }
  \label{fig:walkability.si-emotion-words}
\end{figure*}

\end{document}